\documentclass[]{raa} 

\usepackage{graphicx,times} 
\usepackage{natbib}
\usepackage{amssymb,amsmath}
\bibpunct{(}{)}{;}{a}{}{,}

\usepackage[
  colorlinks=true,       
  linkcolor=blue,        
  citecolor=blue,         
  urlcolor=cyan,         
  filecolor=magenta,     
  linkbordercolor=white  
]{hyperref}

\usepackage{enumitem}

\begin{document}

 \title{Empirical modeling and in-flight characterization of the extended point spread function for the Einstein Probe Wide-field X-ray Telescope
}

 \setcounter{page}{1} 

 \author{Jiayi Chen 
 \inst{1,*}\footnotetext{$*$Corresponding Authors: chenjiay23@mails.tsinghua.edu.cn, panhaiwu@bao.ac.cn, jmao@tsinghua.edu.cn}
 \and Haiwu Pan
 \inst{2,*}
 \and Huaqing Cheng
 \inst{2}
 \and Chen Zhang
 \inst{2,3}
 \and Donghua Zhao
 \inst{2}
 \and Wenxin Wang
 \inst{2}
 \and Jiejia Liu
 \inst{1}
 \and Zhixing Ling
 \inst{2,3} 
 \and Junjie Mao
 \inst{1,*}
 \and Weimin Yuan
 \inst{2,3}
 }

 \institute{Department of Astronomy, Tsinghua University,
 Beijing 100084, China;\\
 \and
 Key Laboratory of Space Astronomy and Technology, National Astronomical
Observatories, Chinese Academy of Sciences, Datun Road 20A, Beijing 100101, China\\
 \and
 School of Astronomy and Space Science, University of Chinese Academy of Sciences,
Yuquan Road 19A, Beijing 100049, China\\
\vs\no
 {\small Received 202x month day; accepted 202x month day}}

\abstract{
The lobster-eye micro-pore optics of the Einstein Probe Wide-field X-ray Telescope (EP/WXT) produce an extended and anisotropic point spread function (PSF), causing bright point sources to contaminate diffuse or extended X-ray emission over large detector areas. We develop an empirical, energy-dependent PSF reconstruction framework for bright-source contamination prediction in EP/WXT observations. Laboratory calibration data are used as consistency checks, while the final reference model is built from in-flight Sco~X-1 observations on CMOS~33. The model combines energy-resolved smoothed maximum profile templates with normalized photon-count ratios in segmented functional regions. Across seven energy bands from 0.4 to 2.0~keV, the extended-to-core count ratio decreases from 7.43 to 3.84, showing that the PSF becomes compact at higher energies. Internal validation with the retained Sco~X-1 sample yields median absolute regional residuals of 16.1--17.7\% and median integrated flux biases below 7.4\%. The resulting CMOS~33-based reference model provides a practical basis for energy-dependent bright-source contamination prediction and threshold-based masking, and future in-flight calibration observations will further improve the accuracy of the PSF model.
}

 \authorrunning{Jiayi Chen et al.} 
 \titlerunning{EP/WXT PSF Reconstruction} 

 \maketitle

%
%
\section{Introduction}
\label{sect:intro}

The concept of wide-field grazing-incidence X-ray imaging with lobster-eye geometries was introduced by \citet{Schmidt1975} and \citet{Angel1979}. Subsequent experimental, analytical, and ray-tracing studies established the feasibility of micro-pore optics (MPO) and characterized their distinctive cruciform response \citep{Kaaret1992,Fraser1993,Willingale1998,Willingale2016,Hudec2024}. The Einstein Probe (EP) was developed to discover and monitor high-energy transients in the time-domain X-ray sky \citep{Yuan2025}. Its primary wide-field instrument, the Wide-field X-ray Telescope (WXT), uses MPO to achieve an instantaneous field of view (FoV) of approximately 3600 square degrees. The LEIA pathfinder demonstrated this imaging technology in orbit \citep{Zhang2022,Ling2023,Cheng2024}. In contrast to conventional Wolter-I focusing optics, the micro-pore lobster-eye configuration produces a characteristic cruciform point spread function (PSF), consisting of a compact central focal spot and two extended orthogonal arms formed by photons with different reflection histories within the MPO channels \citep{Angel1979,Zhao2014,zhao2017,Cheng2025,Cheng2026LEIA}.

The extended and anisotropic WXT PSF redistributes photons from bright point sources over a large fraction of the detector \citep{zhao2017,Cheng2025}. This redistribution is particularly important for analyses of diffuse or extended X-ray emission, where residual photons from bright point sources can bias background estimates and distort low-surface-brightness structures \citep{Snowden2008,Read2011,Clerc2018,Liu2022Clusters}. The primary motivation of this work is therefore to construct a practical PSF model for predicting bright-source contamination and defining regions for threshold-based masking in EP/WXT analyses of diffuse or extended X-ray emission.

The reconstruction of the WXT PSF is non-trivial for three related reasons. First, the MPO system produces a spatially complex, multi-component response with different characteristic scales and surface-brightness gradients, which cannot be adequately described by a simple compact or azimuthally symmetric analytic profile \citep{Zhao2014,zhao2017,Cheng2025}. Second, the relative strength and spatial extent of the extended PSF depend on photon energy, because the efficiency of grazing-incidence reflection changes across the WXT energy range \citep{Zhao2014,zhao2017,Cheng2025}. A single broad-band template would therefore misrepresent the level of bright-source contamination in different energy bands. Third, the finite size and tiled layout of the CMOS detectors introduce source-position-dependent geometric truncation. When a source lies close to a detector edge or chip gap, parts of the extended PSF may fall outside the active detector area, causing direct averages of incomplete observations to underestimate the distant PSF components \citep{Zhang2022,Cheng2024,Cheng2025}. A practical WXT PSF model must therefore account for the intrinsic multi-component morphology, its energy dependence, and its position-dependent realization on the detector plane.

The remainder of this paper is organized as follows. Section~\ref{sect:data} describes the laboratory and in-flight data sets, the selection of the reference CMOS detector, the adopted energy bands, and the functional regions used for the PSF reconstruction. Section~\ref{sect:method} presents the reconstruction method, including coverage-based regional classification, radial profile extraction, and flux compensation for geometrically truncated regions. Section~\ref{sect:template} compares radial profiles across CMOS detectors and between laboratory and in-flight data, and motivates the choice of the final smoothed maximum profile template. Section~\ref{sect:model} presents the energy-dependent CMOS~33 reference PSF model. Section~\ref{sect:validation} evaluates the model performance across photon energy, reconstruction method, and PSF region type. Section~\ref{sect:summary} summarizes the main results.


\section{Data Sets and Functional Region Definition}
\label{sect:data}

\subsection{Data Sets and Reference Sample Selection}
\label{subsect:data_sample}

Three data sets are considered in this work: laboratory $\mathrm{O~K}\alpha$ measurements, a laboratory broad-band scan, and in-flight observations of Sco~X-1. The laboratory data provide controlled calibration references, while the Sco~X-1 data provide an in-orbit sample obtained under the actual observing configuration of WXT. Their detector assignments and pointing numbers are summarized in Table~\ref{tab:data_summary}.

\begin{table*}[!htbp]
\centering
\caption{
Summary of the laboratory calibration and in-flight data sets considered in this work. Pointing numbers are given before and, where applicable, after the data-quality screening described in the text.
}
\label{tab:data_summary}

\footnotesize
\renewcommand{\arraystretch}{1.25}
\setlength{\tabcolsep}{8pt}

\begin{tabular}{
@{}
p{0.34\textwidth}
p{0.27\textwidth}
p{0.29\textwidth}
@{}
}
\hline
Data set & CMOS ID & Pointings \\
\hline

Laboratory $\mathrm{O~K}\alpha$ &
1, 2, 3, 4, 17, 18, 19, 20 &
$3\times3$ per CMOS; 72 in total \\

Laboratory broad-band scan &
9 &
61 original; 56 retained \\

Sco~X-1 CMOS comparison &
33, 35, 36 &
82, 69, and 58; 209 in total \\

Sco~X-1 final sample &
33 &
81--82 retained per energy band \\

\hline
\end{tabular}
\end{table*}

\subsubsection{Laboratory $\mathrm{O~K}\alpha$ Data}
\label{subsubsect: OKa}

\begin{figure*}[!htbp]
 \centering
 \begin{subfigure}[b]{0.32\textwidth}
 \centering
 \includegraphics[width=\textwidth]{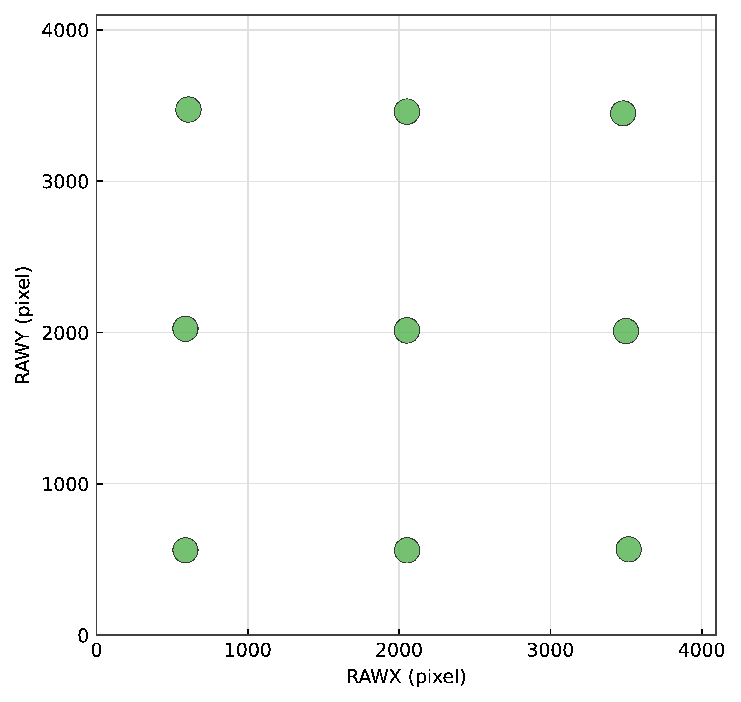}
 \caption{}
 \label{fig:oka_dist}
 \end{subfigure}
 \hfill
 \begin{subfigure}[b]{0.32\textwidth}
 \centering
 \includegraphics[width=\textwidth]{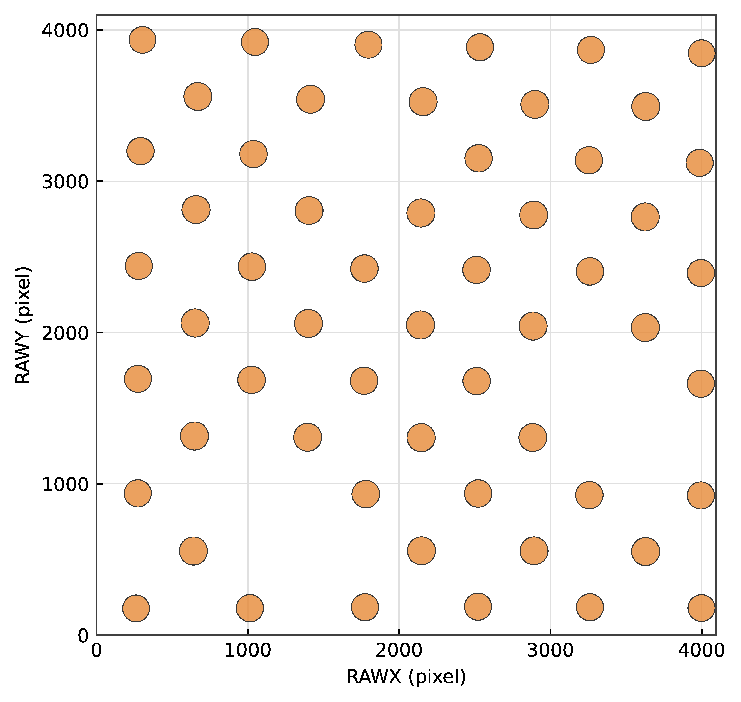}
 \caption{}
 \label{fig:lab_dist}
 \end{subfigure}
 \hfill
 \begin{subfigure}[b]{0.32\textwidth}
 \centering
 \includegraphics[width=\textwidth]{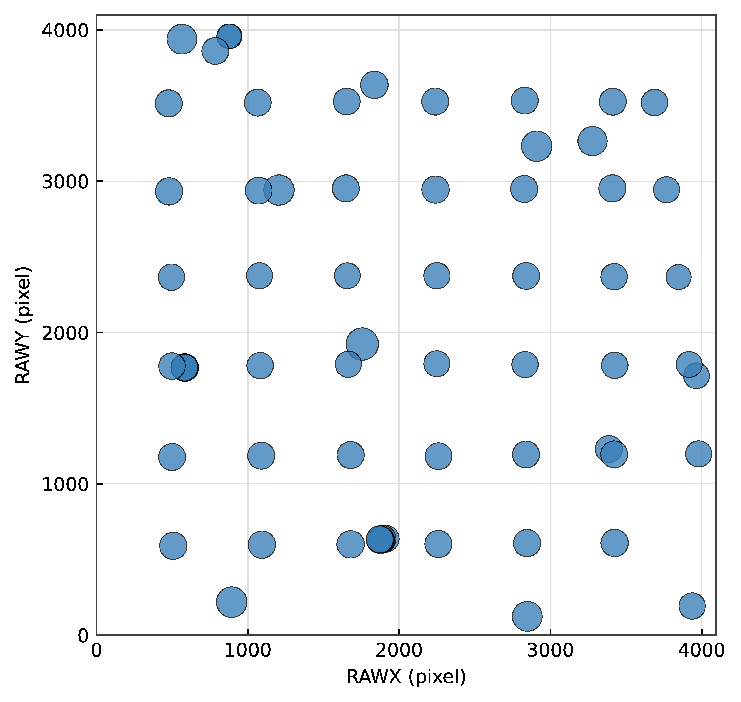}
 \caption{}
 \label{fig:sco_dist}
 \end{subfigure}

 \caption{
 Spatial distributions of the three data sets used in this work, shown
 on a common $4096\times4096$ CMOS detector coordinate system. Marker
 areas scale logarithmically with the photon counts measured in a
 67-pixel-radius central source circle. (a) The representative $3\times3$
 laboratory $\mathrm{O~K}\alpha$ pointing grid on CMOS 17. The pointing
 layouts on the other $\mathrm{O~K}\alpha$ CMOS detectors are nearly
 identical. (b) The 56 retained laboratory broad-band scan pointings on
 CMOS 9. (c) The 82 in-flight Sco~X-1 pointings on CMOS 33. Because the
 photon counts are measured using different event selections for the
 three data sets, the marker sizes are intended to illustrate the spatial
 sampling and photon-statistical range of each data set rather than to
 provide a strictly energy-matched comparison.
 }
 \label{fig:pointing_distribution}
\end{figure*}

Monochromatic fluorescence data were acquired at the 100XF facility using a $\mathrm{SiO}_2$ target to produce the $\mathrm{O~K}\alpha$ line at 0.525~keV \citep{Cheng2025}. For each of eight CMOS detectors (CMOS 1, 2, 3, 4, 17, 18, 19, and 20), a $3\times3$ pointing grid was selected, yielding 72 total pointings. The event selection is performed in the same 0.4--2.0~keV energy range adopted for the main PSF reconstruction. The pointing layouts are nearly identical among the different CMOS detectors; the representative $3\times3$ grid on CMOS 17 is shown in Figure~\ref{fig:pointing_distribution}(a).

These data are useful for testing low-energy detector-to-detector similarities and variations, because the same monochromatic line was measured on multiple CMOS detectors with comparable pointing layouts. However, each CMOS contains only nine sampled source positions, and the sparse $3\times3$ grid is insufficient to characterize the extended, position-dependent WXT PSF over a broad detector area. The laboratory $\mathrm{O~K}\alpha$ measurements are therefore used as a low-energy comparison data set rather than as the basis for the final reference PSF construction.

\subsubsection{Laboratory Broad-band Scan Data}
\label{subsubsect: CMOS9}

The laboratory broad-band scan consists of 61 pointings from a low-energy continuum measurement, with CMOS 9 serving as the reference detector. Compared with the $\mathrm{O~K}\alpha$ data, this scan provides denser spatial sampling on a single CMOS detector, as shown in Figure~\ref{fig:pointing_distribution}(b). During inspection of the broad-band scan data, five pointings located at the extreme edges of the FoV were found to have PSF profiles that differed noticeably from those of the other pointings. These five pointings all contained fewer than 300 photons within the central source circle after energy selection, suggesting that edge obscuration and reduced photon statistics caused severe distortions in the observed PSF morphology. We therefore excluded these five edge pointings from the broad-band scan sample. The remaining 56 pointings provide a useful ground-calibration reference for testing radial profile reconstruction.

Although the laboratory broad-band scan has better single-CMOS spatial sampling than the $\mathrm{O~K}\alpha$ data, it was obtained under a controlled calibration geometry rather than the actual on-orbit observing configuration. In addition, the laboratory scan is a fixed data set and cannot be expanded to improve the coverage of poorly sampled detector regions. It is therefore used as an independent reference for evaluating profile-reconstruction behavior, while the in-flight Sco~X-1 observations are adopted as the primary data set for the final PSF construction.

\subsubsection{In-flight Sco~X-1 Data}
\label{subsubsect: scox1}

\begin{figure*}[!htbp]
 \centering
 \includegraphics[width=\textwidth]{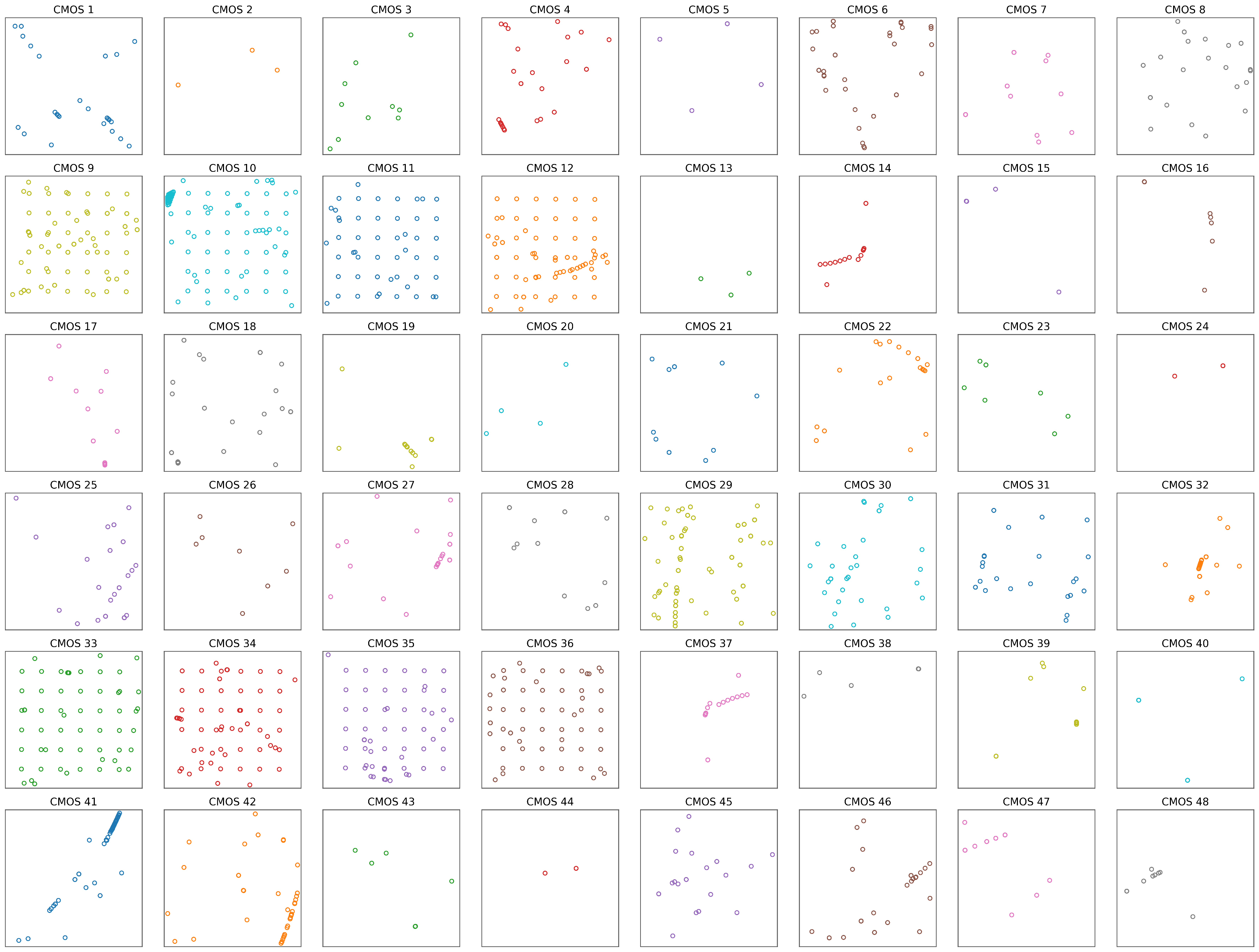}
 \caption{
 Distribution of Sco~X-1 source centroids on all 48 WXT CMOS detectors.
 Each panel corresponds to one CMOS sensor and is plotted in local RAWX--RAWY detector coordinates on a $4096\times4096$ CMOS plane.
 CMOS 9, 10, 11, 12, 33, 34, 35, and 36 show the densest source-position coverage and are considered as initial candidates before detector-quality screening.
 Observation data are current as of June 2025.
 }
 \label{fig:scox1_all_cmos}
\end{figure*}

Sco~X-1 is one of the brightest X-ray sources in the sky and is treated as a point-like source for the present WXT PSF reconstruction. To identify detectors with sufficiently dense spatial sampling, we examined the distribution of Sco~X-1 source centroids across all 48 WXT CMOS detectors, as shown in Figure~\ref{fig:scox1_all_cmos}. CMOS 9, 10, 11, 12, 33, 34, 35, and 36 show the densest source-position coverage and were considered as initial candidates. Detector-quality considerations further reduced this set: CMOS 34 was excluded because of performance degradation associated with micro-meteorite impacts, while CMOS 9, 10, 11, and 12 exhibited gain fluctuations that had not yet been corrected at the time of this analysis. The remaining reliable candidates are CMOS 33, 35, and 36, containing 82, 69, and 58 Sco~X-1 pointings, respectively.

Based on the laboratory broad-band scan, pointings with fewer than 300 photons within the central source circle after energy selection were found to show PSF profiles that differed noticeably from those of higher-count pointings. We therefore require the central source-circle count to be at least 300 photons in each energy band. Since the final reconstruction uses seven energy bands, a total central count of $300\times7=2100$ photons provides a useful lower reference for candidate-CMOS selection. The minimum central counts of CMOS 33, 35, and 36 are 32,651, 14,648, and 28,170, respectively, all well above this requirement. Photon statistics are therefore used only as a threshold criterion, and the final choice among the three candidate CMOS detectors is based on source-position coverage.

\begin{figure*}[!htbp]
 \centering
 \includegraphics[width=0.82\textwidth]{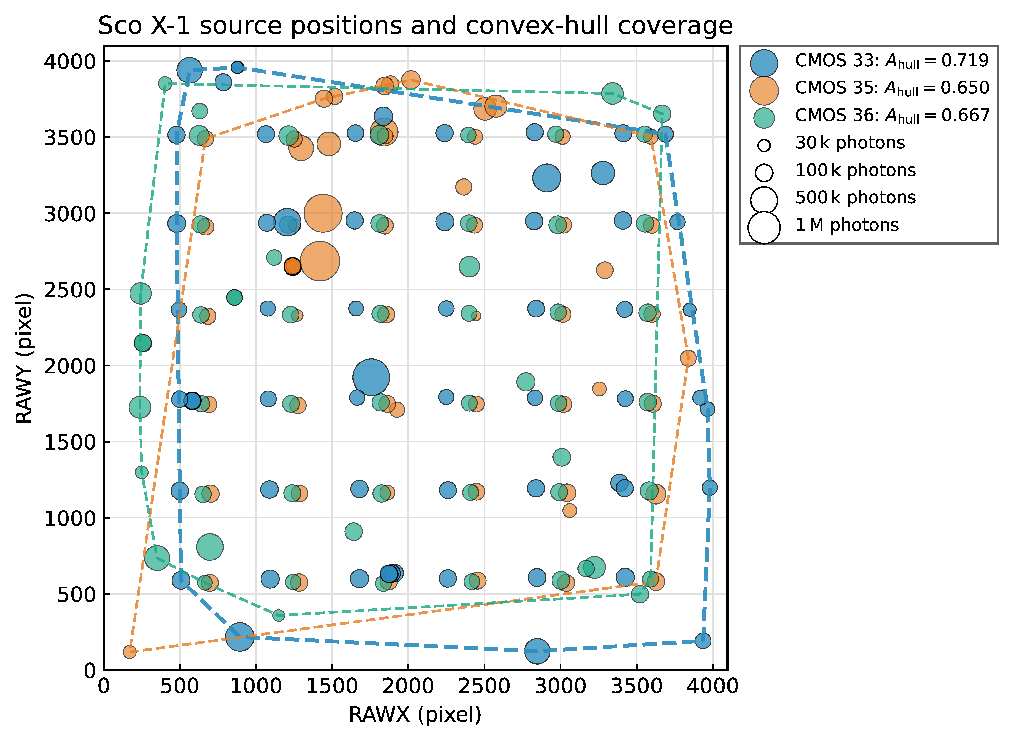}
 \caption{
 Source-position coverage of the Sco~X-1 samples on CMOS~33, 35, and 36. Each marker represents the measured source centroid of one pointing in local RAWX--RAWY detector coordinates, with marker color indicating the CMOS detector. Marker areas are scaled continuously with the square root of the central-circle photon counts, $C_{\rm cfs}$, while the four open circles in the legend provide reference marker sizes corresponding to representative count levels. Dashed outlines with matching colors show the convex hulls of the source positions for each CMOS detector. The corresponding convex-hull area fractions are listed in Table~\ref{tab:cmos_selection}.
 }
 \label{fig:scox1_cmos_selection}
\end{figure*}

To quantify the spatial coverage, we use the convex-hull area fraction, $A_{\rm hull}$, which measures the envelope area covered by the source-position distribution on each candidate CMOS detector. For candidate CMOS detector $i$, it is defined as
\begin{equation}
A_{{\rm hull},i}
=
\frac{
\mathrm{Area}\!\left[
\mathrm{ConvHull}
\left(
\{(x_{i,k},y_{i,k})\}_{k=1}^{N_i}
\right)
\right]
}{
4096 \times 4096
},
\label{eq:ahull_definition}
\end{equation}
where $(x_{i,k},y_{i,k})$ is the measured Sco~X-1 source centroid of pointing $k$ on CMOS detector $i$, and $N_i$ is the number of retained pointings for that detector. The operator $\mathrm{ConvHull}$ denotes the minimum convex polygon enclosing these source positions. The CMOS detector plane is defined in local RAWX--RAWY coordinates with a size of $4096\times4096$ pixels, so $A_{{\rm hull},i}$ is a dimensionless area fraction. The source-position distributions and their convex hulls are shown in Figure~\ref{fig:scox1_cmos_selection}.

\begin{table*}[!htbp]
\centering
\caption{
Comparison of the three candidate CMOS detectors using the Sco~X-1
observations. $C_{\rm cfs}$ is the photon count within the central source
circle of radius 67 detector pixels. The minimum and mean $C_{\rm cfs}$
values show that all three candidates satisfy the photon-statistics
requirement for the seven-band reconstruction. $A_{\rm hull}$ is defined
by Equation~\ref{eq:ahull_definition} and is used as the source-position
coverage metric for selecting the reference CMOS detector.
}
\label{tab:cmos_selection}

\footnotesize
\renewcommand{\arraystretch}{1.2}
\setlength{\tabcolsep}{6pt}

\begin{tabular}{@{}crrrrr@{}}
\hline
CMOS &
Pointings &
\shortstack{Minimum\\$C_{\rm cfs}$} &
\shortstack{Mean\\$C_{\rm cfs}$} &
\shortstack{$A_{\rm hull}$\\fraction} &
Rank \\
\hline
33 & 82 & $32{,}651$ & $136{,}359$ & \textbf{0.719} & 1 \\
36 & 58 & $28{,}170$ & $114{,}802$ & 0.667 & 2 \\
35 & 69 & $14{,}648$ & $159{,}871$ & 0.650 & 3 \\
\hline
\end{tabular}
\end{table*}

As summarized in Table~\ref{tab:cmos_selection}, all three candidates satisfy the photon-statistics requirement, while CMOS~33 provides the largest source-position convex-hull coverage. We therefore select CMOS~33 as the single-CMOS reference detector for the Sco~X-1 PSF reconstruction.

The final PSF reconstruction is therefore based on the in-flight Sco~X-1 observations on CMOS 33, whose source-position distribution is shown in Figure~\ref{fig:pointing_distribution}(c). This choice provides an in-orbit point-source data set with sufficient photon statistics and the best source-position coverage among the reliable candidate detectors. Unlike the fixed laboratory calibration data, the Sco~X-1 sample can also be expanded as additional observations become available, progressively improving the coverage of edge and corner source positions. As additional in-flight observations accumulate, the same reconstruction procedure can be applied to other CMOS detectors with sufficient coverage to construct detector-specific PSF models.

\subsection{Energy Band Definition}
\label{subsect:energy_bands}

The WXT PSF shows a strong dependence on photon energy. As the energy increases, the critical angle for grazing-incidence reflection decreases, resulting in a more compact PSF morphology \citep{Zhao2014,zhao2017,Cheng2025}. To capture this energy dependence, we divide the data into energy bands starting from the 0.4~keV CMOS threshold. Within the 0.4--1.0~keV range, we adopt a fine binning of 0.1~keV. This bin width is primarily motivated by the intrinsic spectral resolution of the CMOS sensors, approximately 100~eV. In addition, these sub-keV bands are chosen to separate energy ranges containing characteristic soft-X-ray emission lines commonly used in diffuse and extended-emission studies, including the N and O line complexes and Fe-L emission \citep{Gu2020FeL,Mao2022RMatrix}. Above 1.0~keV, where the emission is dominated mainly by continuum contributions, we use a single broad band of 1.0--2.0~keV.

For the final CMOS 33 Sco~X-1 sample, the photon-count selection is applied independently in each energy band. A pointing is retained in a given band only if it contains at least 300 photons within the 67-pixel-radius central source circle after the corresponding energy selection. This criterion primarily affects the lowest-energy band and observations near detector edges, where vignetting and geometric effects reduce the effective photon counts. As summarized in Table~\ref{tab:energy_pointings}, 81 pointings are retained in the 0.4--0.5~keV band, while all 82 pointings are retained in the remaining six bands. The retained sample remains statistically sufficient in every band: the minimum retained central count is 311 photons in the lowest-energy band, and the median central count increases from 973 photons at 0.4--0.5~keV to 44,441 photons at 1.0--2.0~keV.

\begin{table*}[!htbp]
\centering
\caption{
Central-aperture photon statistics for the retained CMOS 33 Sco~X-1
pointings in each energy band. Only observations satisfying
$C_{\rm cfs}>300$ are included; the median and minimum counts are calculated
from the retained sample.
}
\label{tab:energy_pointings}

\footnotesize
\renewcommand{\arraystretch}{1.25}
\setlength{\tabcolsep}{7pt}

\begin{tabular}{lrrr}
\hline
Energy band &
\shortstack{Valid\\pointings} &
\shortstack{Median\\$C_{\rm cfs}$} &
\shortstack{Minimum\\$C_{\rm cfs}$} \\
\hline

0.4--0.5 keV & 81 & $973$ & $311$ \\
0.5--0.6 keV & 82 & $2{,}441$ & $804$ \\
0.6--0.7 keV & 82 & $4{,}182$ & $1{,}407$ \\
0.7--0.8 keV & 82 & $5{,}933$ & $2{,}037$ \\
0.8--0.9 keV & 82 & $7{,}689$ & $2{,}662$ \\
0.9--1.0 keV & 82 & $7{,}855$ & $2{,}757$ \\
1.0--2.0 keV & 82 & $44{,}441$ & $15{,}840$ \\

\hline
\end{tabular}
\end{table*}

\subsection{Functional Region Definition}
\label{subsect:regions}

\begin{figure*}[!htbp]
\centering
\begin{minipage}[t]{0.49\textwidth}
 \centering
 \includegraphics[width=\linewidth]{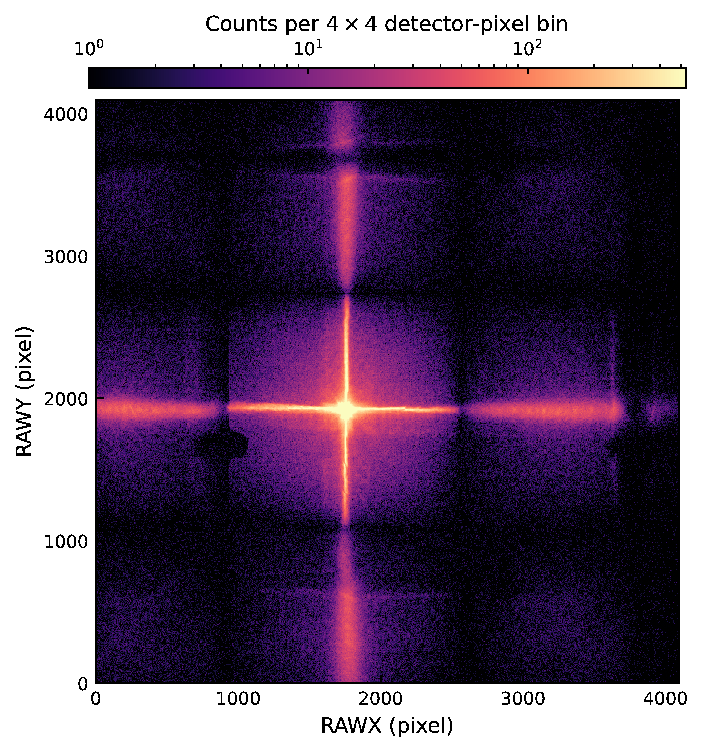}
 \vspace{1mm}
 \centerline{\small (a) In-flight Sco~X-1 observation}
\end{minipage}
\hfill
\begin{minipage}[t]{0.49\textwidth}
 \centering
 \includegraphics[width=\linewidth]{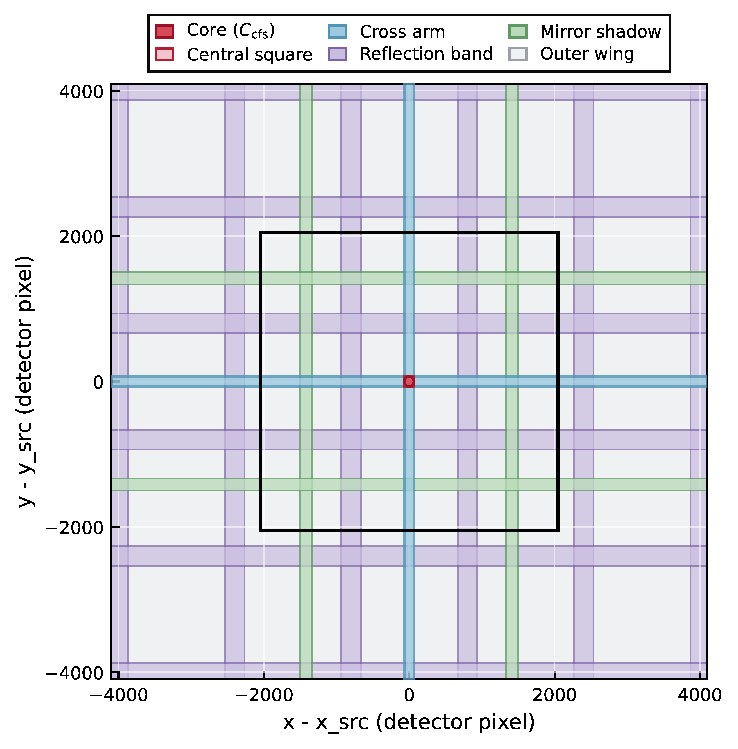}
 \vspace{1mm}
 \centerline{\small (b) Functional-region schematic}
\end{minipage}
\caption{
Observed morphology and functional segmentation of the EP/WXT PSF. Panel~(a) shows an in-flight observation of the bright X-ray point source Sco~X-1 obtained with WXT CMOS~33 on 2024 June 11, with an exposure time of 16,205~s.
The event image is shown in detector coordinates and rebinned so that each displayed bin corresponds to $4\times4$ detector pixels. Panel~(b) shows the functional PSF regions adopted in
the reconstruction, including the Core ($C_{\rm cfs}$), Central square, Cross arm, Reflection band, Mirror shadow, and Outer wing regions. The black square outlines the $4096\times4096$-pixel active area of a single CMOS detector for a source located at the detector center, and therefore
indicates the detector-plane extent corresponding to the FoV of that CMOS. Panel~(a) uses native detector coordinates, whereas panel~(b) uses a source-centered coordinate system.
}
\label{fig:scox1_psf}
\end{figure*}

To describe the complex morphology of the WXT PSF in a quantitative and reproducible way, we define a set of functional regions on the detector plane. All regions are defined relative to the source centroid $(x_{\rm src},y_{\rm src})$ in a source-centered detector coordinate system. The adopted functional regions are shown in Figure~\ref{fig:scox1_psf} and are model definitions for describing the PSF morphology rather than exact physical boundaries of individual optical components.

The numerical boundaries adopted below are nominal reference values derived for source directions close to the WXT field-center geometry used in the present reconstruction. A single CMOS detector covers one quadrant of the FoV of a WXT module \citep{Cheng2025}. Across this limited single-CMOS FoV, the core radius and cross-arm half-width are treated as approximately independent of source position. Calibration studies show that the mismatch between the flat detector plane and the spherical focal surface can introduce mild field-dependent distortions of the PSF \citep{Zhang2022,Cheng2024,Cheng2025}; the corresponding displacement of the reflection bands is neglected as a first-order approximation within one CMOS FoV. The mirror shadow locations are more sensitive to incident direction, as demonstrated by the simulated displacement of the frame shadow across the FoV in Figure~3 of \citet{zhao2017}. The fixed positions adopted below should therefore be regarded as nominal reference values, 
most appropriate for sources near the CMOS center. For a source near the detector boundary, the offset from the nominal central-field shadow position can reach approximately half of the CMOS width, or about 2000 pixels for a 4096-pixel-wide CMOS. If higher modeling accuracy is required near the detector boundary, the incident-direction dependence of the mirror-shadow position should be taken into account. In the present work, this direction dependence is not explicitly modeled, because the fixed-position approximation is sufficient for the intended threshold-based masking application and avoids introducing additional geometric complexity.

Core ($C_{\rm cfs}$) is defined as a circular region centered on the source centroid with a radius of 67 detector pixels, corresponding to the $9.2'$ source-extraction aperture adopted in the standard EP/WXT in-flight calibration analysis \citep{Cheng2026LEIA}. This radius is adopted from the aperture definition recorded in the internal FITS products used in this analysis, and is used here only to define a consistent central normalization region. The photon count within this aperture is denoted by $C_{\rm cfs}$, and all regional photon-count ratios are normalized by this value.

Central square is defined as the intersection of the horizontal and vertical central bands used to construct the segmented PSF model. It is a $134\times134$-pixel square centered on the source, given by
\begin{equation}
 |x-x_{\rm src}|\leq67,\qquad |y-y_{\rm src}|\leq67 .
\end{equation}
This region contains the compact central PSF core, but it is not identical to the circular Core ($C_{\rm cfs}$) aperture. It is used as an operational segmentation element rather than as an independent physical PSF component.

Cross arm represents the principal orthogonal arms of the WXT lobster-eye PSF. The vertical arm is defined by $|x-x_{\rm src}|\leq67$, and the horizontal arm is defined by $|y-y_{\rm src}|\leq67$, with all distances measured in detector pixels. These arms are associated mainly with photons undergoing an odd number of reflections within the MPO channels, and their intersection corresponds to the central square defined above.

Reflection band refers to the quasi-periodic stripe-like low-count structures located at characteristic offsets from the source centroid. They are regions from which photons are efficiently redirected by grazing-incidence reflections into the principal focused structures. In the operational segmentation, reflection bands are represented by horizontal and vertical bands with nominal centers at
\begin{equation}
\begin{aligned}
 d_{{\rm RB},k}^{\pm}
 &=
 \pm(2k+1)\left(D_{\rm refl}+\frac{1}{2}\Delta_{\rm refl}\right),\\
 &\qquad k=0,1,2,\ldots .
\end{aligned}
\end{equation}
Here $D_{\rm refl}=667$ pixels is the nominal separation parameter, and $\Delta_{\rm refl}=267$ pixels is the adopted band width. The sequence is formally unbounded, but only bands intersecting the active $4096\times4096$-pixel CMOS area are observable for a given source position.

Mirror shadow refers to the low-count stripe-like structures produced by obscuration of incident photons by the supporting frame between adjacent MPO plates \citep{zhao2017,Cheng2025}. In the operational segmentation, mirror shadows are represented by horizontal and vertical bands with nominal centers at
\begin{equation}
\begin{aligned}
 d_{{\rm MS},k}^{\pm}
 &=
 \pm(2k+1)\left(D_{\rm mirror}+\frac{1}{2}\Delta_{\rm mirror}\right),\\
 &\qquad k=0,1,2,\ldots .
\end{aligned}
\end{equation}
Here $D_{\rm mirror}=1333$ pixels is the nominal separation parameter, and $\Delta_{\rm mirror}=167$ pixels is the adopted band width. As with the reflection bands, the observable orders are limited by the active CMOS boundary and by the source position on the detector.

Outer wing represents the remaining diffuse, low-surface-brightness component of the PSF outside the core, cross arm, reflection band, and mirror shadow regions. This component is dominated by stray light that is not concentrated into the principal focused structures. Operationally, all segmented regions not assigned to the regions defined above are classified as outer wing.

For each functional region, the regional photon-count ratio is defined as
\begin{equation}
 \mathcal{R}_i(E)=\frac{C_i(E)}{C_{\rm cfs}(E)},
 \label{eq:regional_count_ratio}
\end{equation}
where $C_i(E)$ is the photon count in region $i$ in energy band $E$. Normalization by $C_{\rm cfs}(E)$ removes the dependence on source brightness and allows different pointings and energy bands to be compared on a common scale.

\section{Characterization and Reconstruction of PSF Regions}
\label{sect:method}

\subsection{Coverage-based Regional Classification}
\label{sect:regional_classification}

Based on the functional regions defined in Section~\ref{subsect:regions}, each segmented region is classified according to whether its full geometric area is covered by at least one pointing in the adopted CMOS~33 sample. Regions that are fully contained within the active CMOS area in at least one pointing are classified as empirically constrained, and their photon-count ratios are measured directly from the fully covered observations; pointings in which the same region is clipped by the detector boundary are excluded for that region. Regions that are not fully contained within the active CMOS area in any pointing are classified as profile-assisted regions. For these incomplete regions, the observed counts do not represent the full regional flux and must be supplemented using the radial profile reconstruction described in Section~\ref{sect:radial_profile}.

\begin{figure*}[!htbp]
 \centering
 \begin{subfigure}[b]{0.48\textwidth}
 \centering
 \includegraphics[width=\textwidth]{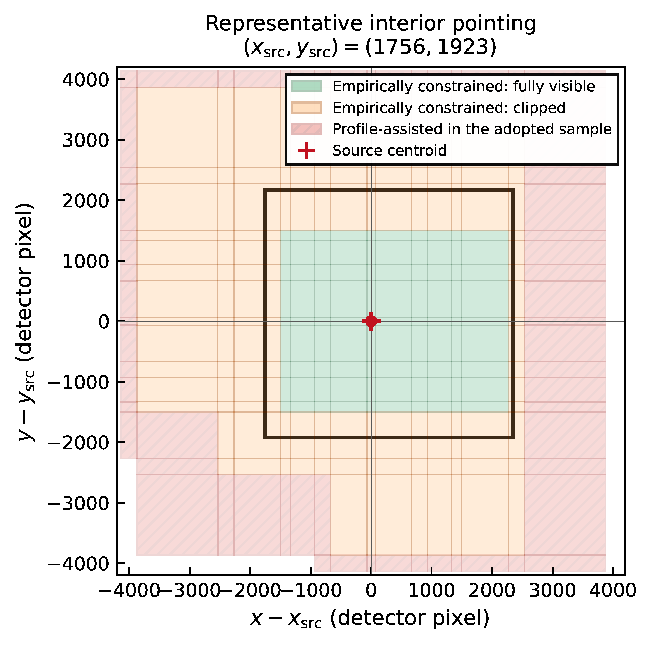}
 \caption{Interior pointing}
 \end{subfigure}
 \hfill
 \begin{subfigure}[b]{0.48\textwidth}
 \centering
 \includegraphics[width=\textwidth]{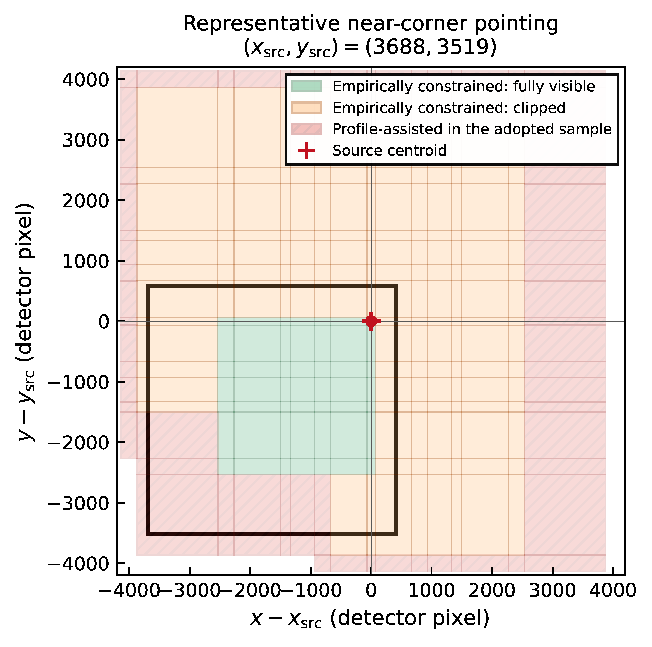}
 \caption{Near-corner pointing}
 \end{subfigure}
 \caption{
 Coverage of the segmented PSF regions for representative interior and near-corner source positions. Coordinates are centered on the source and span $-4096$ to $+4096$ detector pixels along both axes. The black rectangle marks the active $4096\times4096$ CMOS area, whose native coordinates are $0\leq{\rm RAWX},{\rm RAWY}\leq4096$; the black grid delineates the segmented regions. The red marker and circle denote the source centroid and the aperture used to measure $C_{\rm cfs}$. Green and orange regions are empirically constrained by the full CMOS~33 sample, i.e., they are fully covered in at least one observation. Green regions are fully visible in the displayed pointing, whereas orange regions are clipped in the displayed pointing. Red-hatched regions are profile-assisted under the current observational coverage, i.e., they are not fully covered in any pointing of the adopted sample.
 }
 \label{fig:regional_coverage_classification}
\end{figure*}

In the current CMOS~33 model, 202 of the 264 regions are empirically constrained and 62 are profile-assisted. Figure~\ref{fig:regional_coverage_classification} illustrates this classification using representative interior and near-corner source positions. Green and orange regions are both empirically constrained at the sample level, because each of them is fully covered in at least one observation of the adopted sample. In the displayed pointing, green regions are fully visible whereas orange regions are clipped by the active CMOS boundary. Red-hatched regions are profile-assisted under the current observational coverage, because they are not fully covered in any pointing and therefore require profile-based flux compensation.

\subsection{Radial Profile Modeling and Flux Compensation}
\label{sect:radial_profile}

The radial profile is constructed to provide the missing-flux template for the profile-assisted regions identified in Section~\ref{sect:regional_classification}. For each pointing and energy band, horizontal and vertical profiles are extracted in source-centered detector coordinates and normalized by $C_{\rm cfs}$. The radial coordinate is defined as $r=x-x_{\rm src}$ for the horizontal profile and $r=y-y_{\rm src}$ for the vertical profile. The profiles are interpolated onto a common radial grid with a step size of 30 detector pixels over the interval $-4096\leq r\leq4096$. This radial bin size is chosen as a compromise between spatial resolution and statistical stability. A larger bin would smooth out local profile structures, while a smaller bin would introduce overly dense and noisier profile points without providing a practical advantage for flux compensation. For an individual pointing, the horizontal profile is directly sampled only over $-x_{\rm src}\leq r\leq4096-x_{\rm src}$, while the vertical profile is directly sampled only over $-y_{\rm src}\leq r\leq4096-y_{\rm src}$. Values outside the detector-visible interval of that pointing are treated as undefined.

The first step in constructing the common template is to take the maximum value among the available individual profiles at each radial grid point. For a given energy band, the raw maximum profile is defined as
\begin{equation}
 P_{\rm max}(r,E)=\max_j P_j(r,E),
 \label{eq:max_profile}
\end{equation}
where $P_j(r,E)$ is the normalized radial profile of pointing $j$ at radial coordinate $r$ and energy band $E$. The maximum is taken only over pointings that have valid detector coverage at that radial coordinate. This operation is used to recover the upper envelope of the extended cruciform response, which can be suppressed in individual pointings by detector-edge truncation. 
The resulting maximum profile is an intentionally high-side, upper-envelope template rather than an unbiased estimate of the mean PSF. It is intended to estimate the spatial extent and level of bright-source contamination for subsequent threshold-based masking.

The second step is to extend the directly sampled raw maximum profile to the full model range required for flux compensation. The union of the selected pointings provides broad but not always complete coverage over $-4096\leq r\leq4096$. On each side, the outermost valid maximum profile point is connected linearly to zero at the corresponding model boundary. Internal gaps, if present, are filled by linear interpolation. This extrapolated part is not treated as an independent empirical constraint on the PSF; it is used only to provide a continuous spatial template for estimating the missing flux of geometrically truncated regions.

\begin{figure*}[!htbp]
 \centering
 \includegraphics[width=0.95\textwidth]{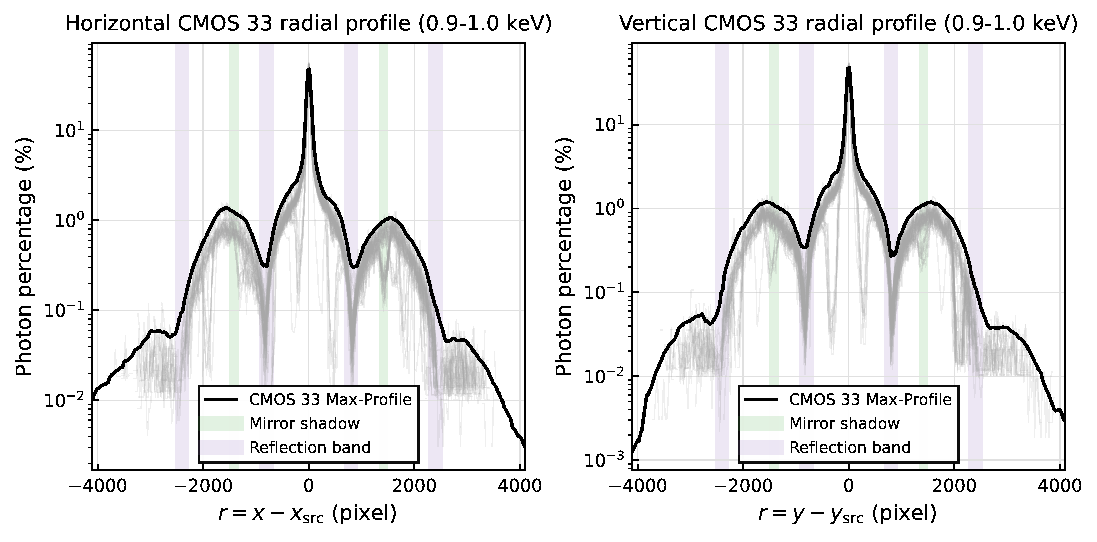}
 \caption{
 Sco~X-1 radial profile reconstruction in the 0.9--1.0~keV band using the selected CMOS~33 data. The radial coordinate is defined as $r=x-x_{\rm src}$ for the horizontal profile and $r=y-y_{\rm src}$ for the vertical profile, in units of CMOS detector pixels. The profile amplitude is normalized by $C_{\rm cfs}$, the photon count within the central circular aperture of radius 67 detector pixels. Thin gray curves show the individual radial profiles from the selected CMOS~33 pointings, while the black curve shows the final maximum profile after linear boundary extension and adaptive smoothing. This curve is used as the spatial template for estimating missing flux in geometrically truncated regions. The green and purple shaded regions mark mirror shadow and reflection band regions, respectively.
 }
 \label{fig:sco_profile_method}
\end{figure*}

The third step is to smooth the extended raw maximum profile. The maximum operation can introduce strong point-to-point fluctuations, especially in faint outer regions where the selected maximum may switch between different pointings. To reduce this artificial jaggedness while preserving the observed PSF morphology, the central region $|r|\leq30$ detector pixels is kept unsmoothed. This protected interval is adopted because smoothing the core would noticeably change the central PSF profile and make the template inconsistent with the observed shape. Outside this region, an adaptive moving-average window that increases with radius is applied:
\begin{equation}
 W(r) =
 1+\alpha |r|,
 \label{eq:smoothing_window}
\end{equation}
where $W(r)$ is the width of the moving-average window at radial coordinate $r$, and $\alpha=0.005$ is the adopted linear-window coefficient. The window size is rounded up to the nearest odd integer. The value $\alpha=0.005$ is selected empirically from the resulting profile shape and stability: it makes the radial profile smoother and more stable while minimizing over-smoothing of real PSF features. The purpose of this smoothing step is therefore to suppress the jagged fluctuations introduced by the maximum-profile construction and to obtain a stable radial template for bright-source contamination prediction. A representative example of this procedure is shown in Fig.~\ref{fig:sco_profile_method}, where the individual CMOS~33 radial profiles, the extended and smoothed maximum profile, and the corresponding mirror-shadow and reflection-band regions are compared for the 0.9--1.0~keV band.

\subsection{Synthesis of the Reference PSF Model}

The final stage of the reconstruction combines the directly measured photon-count ratios of the empirically constrained regions with radial profile-based estimates for the profile-assisted regions. For each segmented region and energy band, the model provides the normalized count ratio defined in Equation~\ref{eq:regional_count_ratio}.

For an empirically constrained region, $\mathcal{R}_i(E)$ is calculated from the average of the observations in which that region is fully contained within the active CMOS area. Observations in which the same region is partially truncated are excluded from the empirical average. For a profile-assisted region, $C_i(E)$ is reconstructed using the radial profile template and empirical normalization factors derived from empirically constrained regions with similar geometries.

The resulting set of regional photon-count ratios and energy-resolved radial templates forms the CMOS~33-based reference PSF model used in the following sections. The model retains direct observational constraints wherever complete regional coverage is available in the adopted sample, while providing a consistent reconstruction for regions that lack such coverage because of detector-edge truncation. Because the classification depends on the source-position coverage of the adopted data set, the assignment of individual regions may be updated when additional in-flight observations are incorporated.

\section{Selection of the Final Radial Profile Template}
\label{sect:template}

The reconstruction method described in Section~\ref{sect:method} requires a radial profile template that preserves the extended cruciform PSF while remaining robust against detector-edge truncation and photon noise. We therefore compare the available laboratory and in-flight data sets and evaluate the mean profile, raw maximum profile, and smoothed maximum profile constructions.

\subsection{Cross-CMOS comparison from laboratory $\mathrm{O~K}\alpha$ data}
\label{sect:cross_cmos_comparison}

The laboratory $\mathrm{O~K}\alpha$ data are used to examine low-energy radial-profile differences among CMOS detectors. For each of the eight selected CMOS detectors, one horizontal and one vertical radial profile are constructed by combining its $3\times3$ pointings. These profiles are compared with the ensemble median profile of the eight CMOS detectors. For a CMOS profile $P_m(r)$, the relative residual is defined as
\begin{equation}
    \Delta_m(r)=\frac{P_m(r)-P_{\rm med}(r)}{P_{\rm med}(r)},
    \label{eq:cross_cmos_fractional_residual}
\end{equation}
where $m$ is the CMOS ID of the laboratory $\mathrm{O~K}\alpha$ sample listed in Table~\ref{tab:data_summary}, and $P_{\rm med}(r)$ is the ensemble median profile at the same radial coordinate.

To evaluate the profile differences relative to their uncertainties, we further define the standardized residual as

\begin{equation}
    z_m(r)=\frac{P_m(r)-P_{\rm med}(r)}{\sqrt{\sigma_m^2(r)+\sigma_{\rm med}^2(r)}},
    \label{eq:cross_cmos_standardized_residual}
\end{equation}
where $\sigma_m(r)={\rm Std}_{j}[P_{m,j}(r)]$ is the empirical standard deviation among the $3\times3$ pointings of CMOS $m$, and $\sigma_{\rm med}(r)={\rm median}_{m}[\sigma_m(r)]$ is the median of these within-CMOS profile scatters over the eight CMOS detectors.

\begin{figure*}[!htbp]
    \centering
    \includegraphics[width=\textwidth]{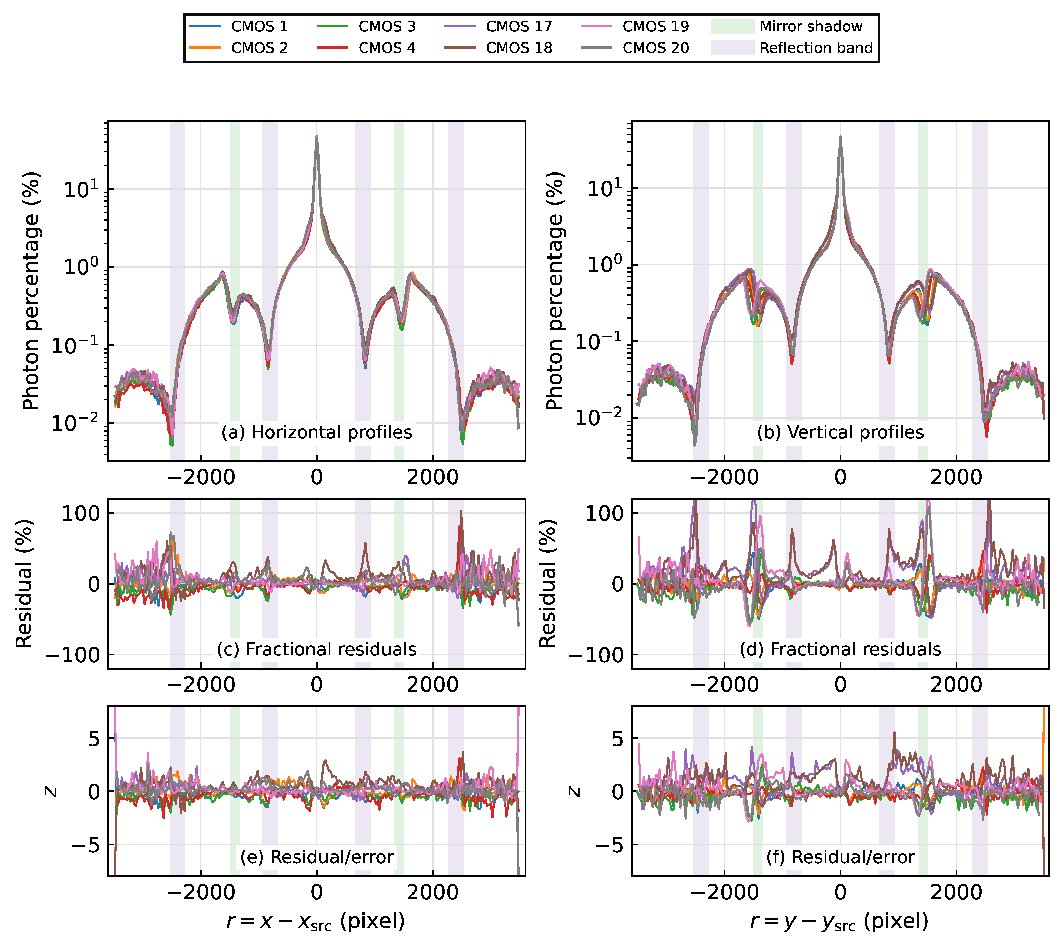}
    \caption{
    Cross-CMOS comparison of radial profiles derived from the laboratory $\mathrm{O~K}\alpha$ data. Panels~(a) and (b) show the horizontal and vertical profiles constructed from the $3\times3$ pointings of each CMOS detector; panels~(c) and (d) show the fractional residuals defined in Equation~\ref{eq:cross_cmos_fractional_residual}; and panels~(e) and (f) show the standardized residuals $z_m$ defined in Equation~\ref{eq:cross_cmos_standardized_residual}, which measure the profile differences relative to their combined uncertainties. Green and purple shaded bands indicate mirror shadow and reflection band regions, respectively.
    }
    \label{fig:oka_cmos_profile_residual}
\end{figure*}

Figure~\ref{fig:oka_cmos_profile_residual} shows that the CMOS-to-CMOS scatter is small in regions with relatively high profile amplitude. For bins with median photon percentage $\geq0.7\%$, the median scatter is 5.3\% in the horizontal profile and 7.2\% in the vertical profile, with 90th-percentile values of 10.2\% and 16.5\%, respectively. Larger relative scatter occurs mainly in low-flux regions, where the small denominator amplifies residuals. The standardized residuals remain close to zero over most of the radial range, indicating that many of the large fractional deviations in low-flux regions are small relative to the corresponding uncertainties. Localized larger deviations are present in some weak PSF structures. The main PSF structures are therefore broadly consistent among the sampled CMOS detectors, while detector-to-detector differences may become relevant only in the far wings, mirror shadow edges, and other weak structures. Since the final model is constructed only from Sco~X-1 observations on CMOS~33, cross-CMOS mixing is avoided. 
This comparison does not constitute a full detector-to-detector PSF calibration, and the accuracy of the CMOS~33 realization for other CMOS detectors remains to be established.

\subsection{Laboratory versus in-flight radial profiles}
\label{sect:lab_inflight_profiles}

\begin{figure*}[!htbp]
    \centering
    \includegraphics[width=\textwidth]{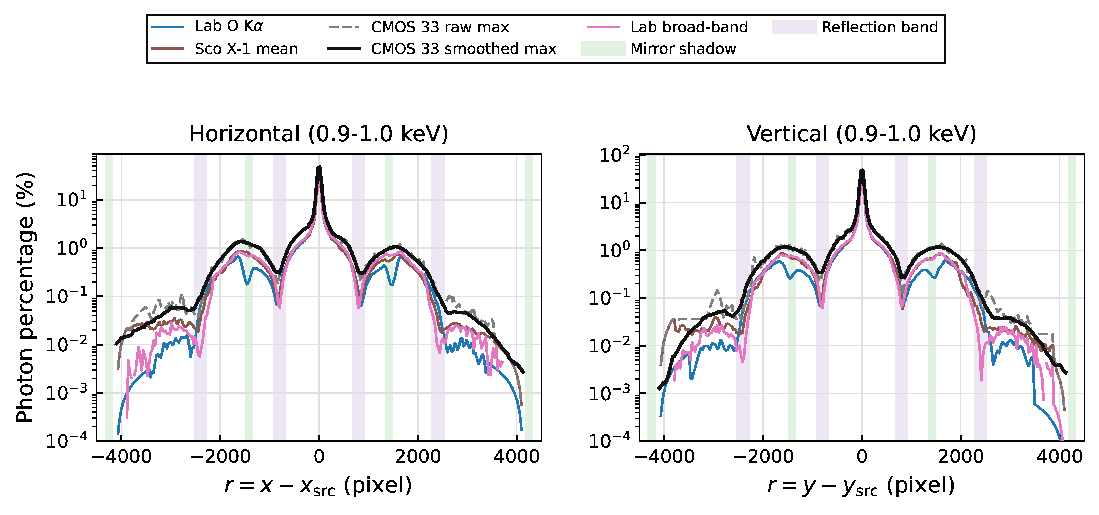}
    \caption{
    Comparison of laboratory and in-flight PSF radial profiles in the 0.9--1.0~keV band. The left and right panels show the horizontal and vertical radial profiles, respectively. The curves correspond to the laboratory $\mathrm{O~K}\alpha$ profile, Sco~X-1 mean profile, CMOS~33 raw maximum profile, CMOS~33 smoothed maximum profile, and laboratory broad-band profile. Green and purple shaded bands indicate mirror shadow and reflection band regions, respectively.
    }
    \label{fig:comp_all}
\end{figure*}

Next we compare the laboratory $\mathrm{O~K}\alpha$, laboratory broad-band, and in-flight Sco~X-1 CMOS~33 radial profiles across the seven energy bands. This comparison characterizes the difference between ground-calibration data and real in-flight observations. We denote the CMOS~33 smoothed maximum profile by $S$, the Sco~X-1 mean profile by $M$, the laboratory $\mathrm{O~K}\alpha$ profile by $L_{\mathrm{O\,K}\alpha}$, and the laboratory broad-band profile by $L_{\rm BB}$. For each comparison profile $X$, the ratio $S/X$ measures the relative profile level, and $f(S>X)$ gives the fraction of radial bins in which the smoothed maximum profile is higher. Figure~\ref{fig:comp_all} shows the 0.9--1.0~keV band as an illustrative example, while Table~\ref{tab:comparison_relative_level} summarizes all energy bands.

Quantitatively, Table~\ref{tab:comparison_relative_level} shows that $S$ is systematically higher than the Sco~X-1 mean profile and the laboratory profiles across all seven energy bands. The excess relative to the Sco~X-1 mean profile is modest but persistent, while the contrast relative to the laboratory profiles is generally larger. Thus, the in-flight smoothed maximum profile traces a higher extended envelope than either the laboratory profiles or the mean in-flight profile, especially in the low-surface-brightness wings. We therefore adopt the in-flight Sco~X-1 profiles as the basis of the final radial templates.

\begin{table*}[!htbp]
\centering
\caption{
Relative level of the CMOS~33 smoothed maximum profile compared with the Sco~X-1 mean profile and laboratory profiles. Here $S$ is the CMOS~33 smoothed maximum profile, $M$ is the Sco~X-1 mean profile, $L_{\mathrm{O\,K}\alpha}$ is the laboratory $\mathrm{O~K}\alpha$ profile, and $L_{\rm BB}$ is the laboratory broad-band profile. The quantity $f(S>X)$ is the fraction of radial bins in which $S$ is higher than comparison profile $X$.
}
\label{tab:comparison_relative_level}
\footnotesize
\renewcommand{\arraystretch}{1.15}
\setlength{\tabcolsep}{4.2pt}
\begin{tabular}{lrrrrrr}
\hline
Energy band &
$S/M$ &
$f(S>M)$ &
$S/L_{\mathrm{O\,K}\alpha}$ &
$f(S>L_{\mathrm{O\,K}\alpha})$ &
$S/L_{\rm BB}$ &
$f(S>L_{\rm BB})$ \\
\hline
0.4--0.5 keV & 1.83 & 91.9\% & 3.97 & 100.0\% & 2.82 & 100.0\% \\
0.5--0.6 keV & 1.81 & 98.2\% & 3.40 & 100.0\% & 2.47 & 100.0\% \\
0.6--0.7 keV & 1.76 & 96.7\% & 2.97 & 100.0\% & 2.09 & 100.0\% \\
0.7--0.8 keV & 1.75 & 95.6\% & 2.90 & 100.0\% & 1.97 & 99.8\% \\
0.8--0.9 keV & 1.72 & 96.3\% & 2.74 & 100.0\% & 1.97 & 100.0\% \\
0.9--1.0 keV & 1.65 & 90.8\% & 2.56 & 100.0\% & 1.83 & 99.8\% \\
1.0--2.0 keV & 1.67 & 99.1\% & 1.60 & 88.1\% & 2.03 & 100.0\% \\
\hline
\end{tabular}
\end{table*}

\subsection{Mean profile versus maximum profile reconstruction}
\label{sect:mean_max_profiles}

Within the Sco~X-1 CMOS~33 data set, we compare the mean profile, raw maximum profile, and smoothed maximum profile constructions. The mean profile provides a statistically stable average radial shape, but it can be suppressed when part of the extended PSF falls outside the active CMOS area. The raw maximum profile takes the maximum available normalized profile value at each radial coordinate and therefore traces an upper envelope, but it is sensitive to positive noise fluctuations in low-count edge regions. The smoothed maximum profile is designed as a compromise: it preserves the extended envelope while suppressing the jagged fluctuations of the raw maximum profile. We quantify this behavior using the ratio $S/R$, the fraction $f(S>R)$, and the roughness, defined as the median absolute second difference of $\log_{10}$ profile values.

Table~\ref{tab:comparison_relative_level} shows that the smoothed maximum profile is higher than the mean profile in most radial bins, while Table~\ref{tab:comparison_smoothness_behavior} shows that it remains close to the raw maximum profile in overall level. It is not required to be larger than the raw maximum profile at every radial bin, because smoothing can locally reduce positive fluctuations amplified by the pointwise maximum operation. At the same time, the roughness is reduced by about 80--90\%, demonstrating that the smoothing strongly suppresses high-frequency noise. 
The smoothed maximum profile is therefore adopted as the upper-envelope template for the profile-assisted reconstruction.

\begin{table*}[!htbp]
\centering
\caption{
Smoothness behavior of the CMOS~33 smoothed maximum profile relative to the raw maximum profile. Here $S$ is the smoothed maximum profile and $R$ is the raw maximum profile. The quantity $f(S>R)$ is the fraction of radial bins in which $S$ is higher than $R$. Roughness is defined as the median absolute second difference of $\log_{10}$ profile values; smaller values indicate smoother profiles.
}
\label{tab:comparison_smoothness_behavior}
\footnotesize
\renewcommand{\arraystretch}{1.15}
\setlength{\tabcolsep}{4.2pt}
\begin{tabular}{lrrrrr}
\hline
Energy band &
$S/R$ &
$f(S>R)$ &
Roughness($R$) &
Roughness($S$) &
Reduction \\
\hline
0.4--0.5 keV & 0.93 & 36.6\% & 0.058 & 0.012 & 78.4\% \\
0.5--0.6 keV & 0.99 & 48.0\% & 0.078 & 0.012 & 85.2\% \\
0.6--0.7 keV & 1.00 & 49.3\% & 0.080 & 0.010 & 87.5\% \\
0.7--0.8 keV & 1.00 & 50.4\% & 0.070 & 0.010 & 86.3\% \\
0.8--0.9 keV & 1.01 & 52.2\% & 0.072 & 0.009 & 87.5\% \\
0.9--1.0 keV & 0.99 & 44.7\% & 0.052 & 0.010 & 80.9\% \\
1.0--2.0 keV & 1.02 & 57.9\% & 0.059 & 0.008 & 86.5\% \\
\hline
\end{tabular}
\end{table*}

\section{Energy-dependent CMOS~33 Reference PSF Model}
\label{sect:model}

After selecting the in-flight Sco~X-1 CMOS~33 data as the basis of the final radial template, we construct the energy-dependent CMOS~33 reference PSF model in seven energy bands from 0.4 to 2.0~keV. The model contains two complementary components: energy-dependent smoothed maximum profiles describing the radial behavior of the cruciform structure, and segmented regional photon-count ratios describing the relative strengths of the functional PSF regions.

\subsection{Energy-dependent radial templates}
\label{sect:model_profiles}

\begin{figure*}[!htbp]
    \centering
    \includegraphics[width=\textwidth]{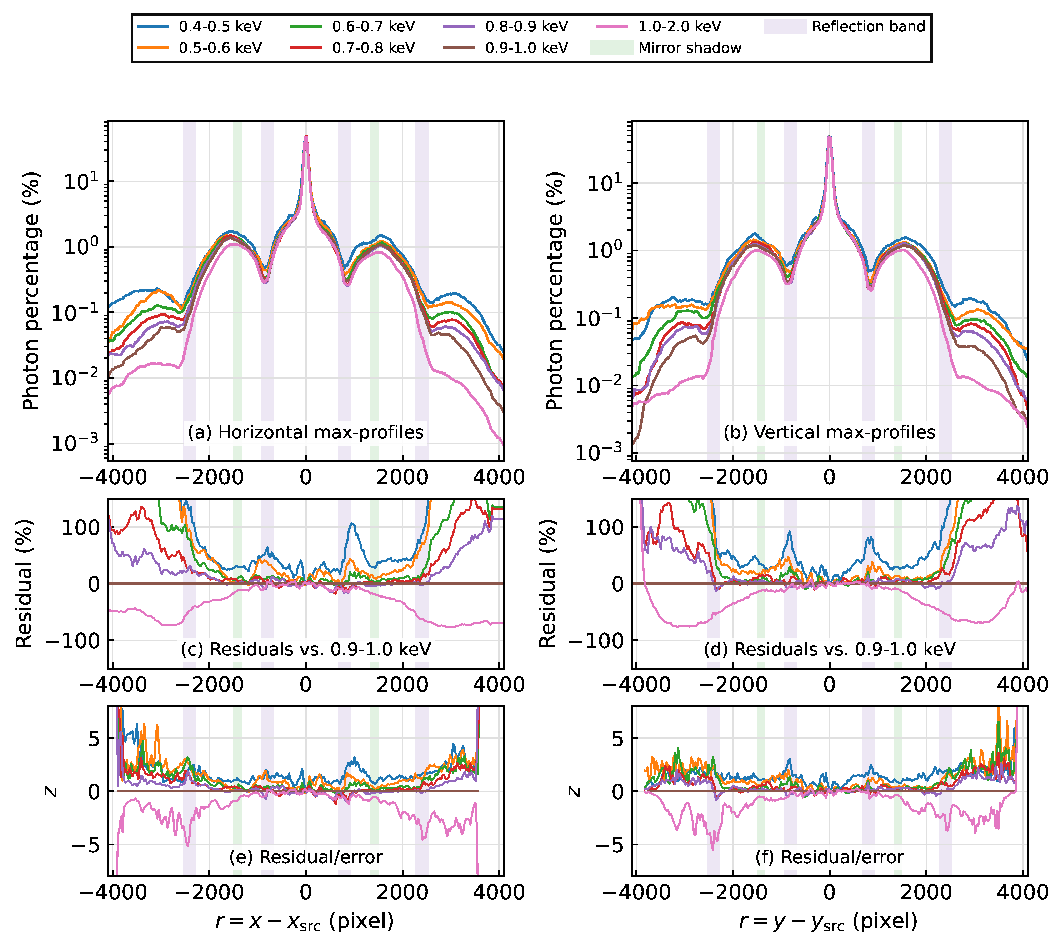}
    \caption{
    Energy dependence of the CMOS~33 Sco~X-1 smoothed maximum profiles.
    Panels~(a) and (b) show the horizontal and vertical radial templates in
    seven energy bands from 0.4 to 2.0~keV; panels~(c) and (d) show the relative
    residuals with respect to the 0.9--1.0~keV reference profile; and
    panels~(e) and (f) show the corresponding standardized residuals, normalized by the combined pointing-to-pointing profile scatter of each energy band and the reference band.
    Green and purple shaded bands indicate mirror shadow and reflection band regions, respectively.
    }
    \label{fig:energy_profile}
\end{figure*}

The radial templates are derived independently in each energy band from the retained CMOS~33 Sco~X-1 pointings. The horizontal and vertical profiles are normalized by $C_{\rm cfs}$ and combined using the smoothed maximum profile construction described in Section~\ref{sect:radial_profile}. Figure~\ref{fig:energy_profile} compares the resulting profiles and shows their fractional differences relative to the 0.9--1.0~keV template, which is used as a reference band for visualizing the energy dependence.

The relative residuals are calculated in the same form as in Section~\ref{sect:cross_cmos_comparison}, with the 0.9--1.0~keV profile used as the reference. The standardized residuals are normalized by the combined pointing-to-pointing profile scatter of the energy band and the reference band.

Figure~\ref{fig:energy_profile} shows that the energy dependence is weak near the central peak but strong in the extended wings. Combining the horizontal and vertical profiles, the mean $P_{\rm max}$ within $|r|<300$ detector pixels remains in the narrow range of 10.7--11.7\%, and the central peak stays at approximately 47.0--49.0\%. In contrast, the mean $P_{\rm max}$ at $|r|\geq1500$ detector pixels decreases from 0.4\% to 0.2\% from the lowest to the highest energy band; at $|r|\geq2500$ detector pixels, it decreases by more than an order of magnitude. The median residual in the outer-wing region relative to the 0.9--1.0~keV profile changes from strongly positive at low energy to negative in the 1.0--2.0~keV band. 
The standardized residuals show that the energy-dependent differences in the extended PSF remain appreciable relative to the typical pointing-to-pointing scatter.
Thus, the central PSF structure is relatively stable with energy, whereas the extended wings and the structures associated with the reflection band and mirror shadow regions are much stronger at low energies and weaker at high energies.

\subsection{Regional photon-count ratio model}
\label{sect:model_regional}

\begin{figure*}[!htbp]
    \centering
    \includegraphics[width=0.82\textwidth]
    {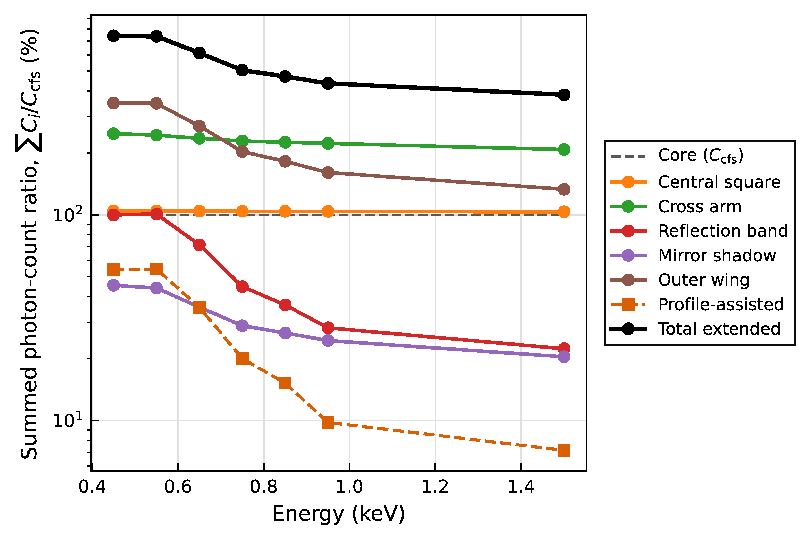}
    \caption{
    Energy dependence of the grouped regional photon-count ratios in the final CMOS~33 PSF model. Each curve gives the summed photon-count ratio, $100\%\times\sum_i C_i/C_{\rm cfs}$, for one group of segmented PSF regions. The functional-region groups follow the definitions shown in Figure~\ref{fig:scox1_psf}(b). The label ``Profile-assisted'' denotes the subset of regions reconstructed through radial profile compensation, and the label ``Total extended'' denotes the sum of the cross arm, reflection band, mirror shadow, and outer wing groups. Points are plotted at the energy-band centers, with the 1.0--2.0~keV band represented at 1.5~keV. A logarithmic vertical scale is used to display both the dominant and weaker components. 
    }
    \label{fig:regional_fraction_energy}
\end{figure*}

We then measure the energy dependence of the segmented regional model. For a given region $i$ and energy band $E_k$, the regional photon-count ratio is
\begin{equation}
    \mathcal{R}_{i,k}
    =
    \frac{C_{i,k}}{C_{{\rm cfs},k}},
    \label{eq:model_regional_ratio}
\end{equation}
where $C_{i,k}$ is the modeled photon count in region $i$ and $C_{{\rm cfs},k}$ is the corresponding core count. Empirically constrained regions are measured from fully covered observations, while profile-assisted regions are reconstructed using the corresponding maximum profile template. To summarize the 264-region model in the main text, we group the regional ratios as
\begin{equation}
    \mathcal{R}_{{\rm group},k}
    =
    \sum_{i\in{\rm group}} \mathcal{R}_{i,k}.
    \label{eq:model_grouped_ratio}
\end{equation}
The groups shown in Figure~\ref{fig:regional_fraction_energy} are the core, central square, cross arm, reflection band, mirror shadow, outer wing, profile-assisted subset, and total extended component.

Figure~\ref{fig:regional_fraction_energy} shows that the grouped regional ratios follow the same energy dependence as the radial templates. The total extended component decreases from 742.7\% to 383.6\% of $C_{\rm cfs}$ from the lowest to the highest energy band, corresponding to a decrease of about 48.0\%. The strongest declines occur in the outer wing and reflection band groups, whereas the cross arm changes more gradually and the central square remains nearly constant at approximately 103.0--104.0\% of $C_{\rm cfs}$. The profile-assisted subset also decreases from about 54.0\% to about 7.0\%, indicating that the profile-assisted reconstruction is dominated by low-energy extended structures.

\section{Model Validation and Performance}
\label{sect:validation}

This section evaluates the internal consistency of the final energy-dependent PSF model. The validation is performed at the level of segmented photon-count ratios, because the 264-region representation is the direct output of the reconstruction framework. Since the validation uses the same retained CMOS~33 Sco~X-1 data set from which the empirical model is derived, the results should be interpreted as an internal consistency test rather than as an independent external validation.

For a visible region $i$, pointing $j$, and energy band $k$, the fractional residual is defined as
\begin{equation}
    \delta_{i,j,k} =
    \frac{
    \mathcal{R}^{\rm pred}_{i,j,k}
    -
    \mathcal{R}^{\rm obs}_{i,j,k}}
    {\mathcal{R}^{\rm obs}_{i,j,k}},
    \label{eq:fractional_residual}
\end{equation}
where the predicted and observed ratios are normalized by the same central aperture count. Regional residual statistics include only segmented regions with at least 20 observed counts, $C^{\rm obs}_{i,j,k}\geq20$, to reduce the influence of large fractional fluctuations in very low-count regions.

The signed absolute count residual is defined as
\begin{equation}
\Delta C_{i,j,k}
=
C_{{\rm cfs},j,k}
\left(
\mathcal{R}^{\rm pred}_{i,j,k}
-
\mathcal{R}^{\rm obs}_{i,j,k}
\right),
\label{eq:absolute_count_residual}
\end{equation}
where $\Delta C_{i,j,k}$ is the signed absolute count residual for region $i$, pointing $j$, and energy band $k$; $C_{{\rm cfs},j,k}$ is the observed photon count within the central aperture; and $\mathcal{R}^{\rm pred}_{i,j,k}$ and $\mathcal{R}^{\rm obs}_{i,j,k}$ are the predicted and observed photon-count ratios, respectively. Positive and negative $\Delta C_{i,j,k}$ denote overprediction and underprediction.

The standardized residual is defined as
\begin{equation}
\eta_{i,j,k}
=
\frac{
\mathcal{R}^{\rm pred}_{i,j,k}
-
\mathcal{R}^{\rm obs}_{i,j,k}
}{
\sigma\!\left(\mathcal{R}^{\rm obs}_{i,j,k}\right)
},
\label{eq:standardized_residual}
\end{equation}
where $\eta_{i,j,k}$ is the standardized residual and
$\sigma\!\left(\mathcal{R}^{\rm obs}_{i,j,k}\right)$ is the statistical uncertainty of the observed photon-count ratio. Thus, $\eta_{i,j,k}$ measures the model--data difference in units of the observational statistical uncertainty.

\subsection{Full-sample validation}
\label{sect:validation_sample}

\begin{figure*}[!htbp]
    \centering
    \includegraphics[width=\textwidth]
    {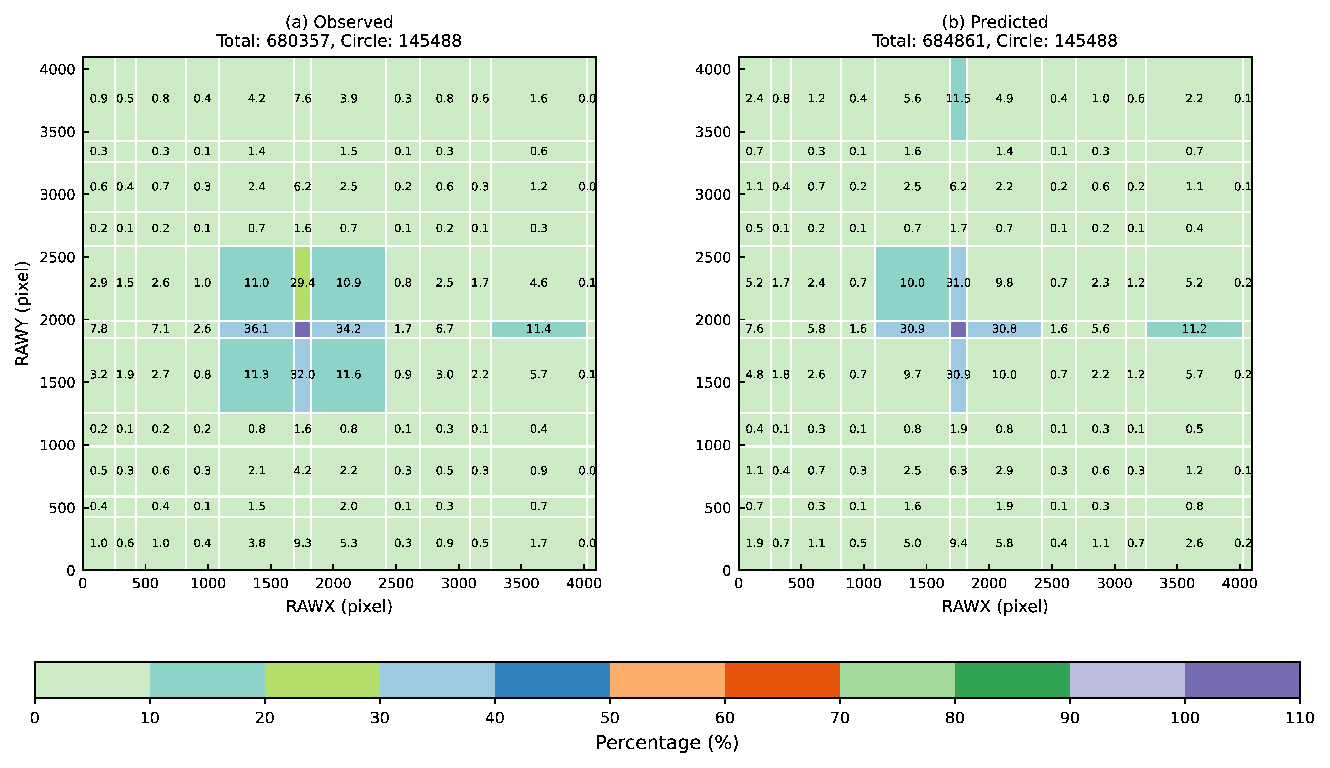}
    \caption{
    Observed and predicted segmented PSF maps for a representative CMOS~33
    Sco~X-1 observation in the 0.9--1.0~keV band. Panels~(a) and (b) show
    the observed and predicted regional photon-count ratios,
    $100\%\times\mathcal{R}^{\rm obs}_i$ and
    $100\%\times\mathcal{R}^{\rm pred}_i$, respectively, following the ratio
    definition in Equation~\ref{eq:model_regional_ratio}. The same
    segmentation and color scale are used in both panels, and the counts
    within the displayed segmented regions and within the central aperture
    are reported above each panel.
    }
    \label{fig:checkerboard_obs_pred}
\end{figure*}

We first apply the validation to every retained CMOS~33 pointing in all seven energy bands. Figure~\ref{fig:checkerboard_obs_pred} shows one representative 0.9--1.0~keV case to illustrate the segmented comparison between observed and predicted regional ratios, where the ratio definition follows Equation~\ref{eq:model_regional_ratio}. This example is used only as a visual illustration; the quantitative performance is evaluated from the full sample using the fractional residual $\delta_{i,j,k}$ defined in Equation~\ref{eq:fractional_residual}. For pointing $j$ and energy band $k$, the integrated visible-flux bias is defined as
\begin{equation}
    B_{j,k} =
    \frac{
    \sum_i \mathcal{R}^{\rm pred}_{i,j,k}
    -
    \sum_i \mathcal{R}^{\rm obs}_{i,j,k}}
    {\sum_i \mathcal{R}^{\rm obs}_{i,j,k}},
    \label{eq:total_flux_bias}
\end{equation}
where the sum includes all visible segmented regions with finite observed and predicted ratios.

In the representative case, 129 segmented regions satisfy the 20-count threshold, and the median absolute regional residual is 12.8\%. For the full sample, Table~\ref{tab:validation_by_energy} shows that the median absolute residual is stable across energy, ranging from 16.1\% to 17.7\%. The 68th-percentile residual is approximately 27--33\%, while the 90th-percentile residual is larger because faint peripheral regions can produce large fractional deviations even when their absolute flux contribution is small.

The median visible-flux bias is positive in every energy band but remains below 7.4\%. It decreases from 5.9--7.4\% below 0.6~keV to 2.4\% in the 1.0--2.0~keV band. The positive visible-flux bias is consistent with the high-side nature of the adopted reconstruction, to which the smoothed maximum profile used for the profile-assisted regions can contribute. In threshold-based masking applications, this bias can increase the spatial extent of the regions exceeding the adopted contamination threshold. The integrated flux agreement is therefore more stable than the distribution of individual regional residuals.

\begin{table*}[!htbp]
\centering
\caption{
Full-sample validation statistics for the retained CMOS~33 Sco~X-1 pointings.
The tabulated median, 68th-percentile, and 90th-percentile values are
calculated from $|\delta_{i,j,k}|$ defined in Equation~\ref{eq:fractional_residual},
using only regions with
$C^{\rm obs}_{i,j,k}\geq20$. The ``Compared regions'' column gives the
number of region--observation pairs satisfying this threshold in each energy
band. The median flux bias is the median of $B_{j,k}$ defined in
Equation~\ref{eq:total_flux_bias} over all retained pointings in the
corresponding energy band.
}
\label{tab:validation_by_energy}
\footnotesize
\begin{tabular}{lrrrrrr}
\hline
Energy band &
Pointings &
Compared regions &
Median $|\delta|$ &
$P_{68}(|\delta|)$ &
$P_{90}(|\delta|)$ &
Median flux bias \\
\hline
0.4--0.5 keV & 81 & 3306 & 16.3\% & 27.1\% & 61.6\% & 5.9\% \\
0.5--0.6 keV & 82 & 5437 & 17.7\% & 32.6\% & 84.2\% & 7.4\% \\
0.6--0.7 keV & 82 & 6135 & 17.5\% & 31.1\% & 82.8\% & 6.3\% \\
0.7--0.8 keV & 82 & 6189 & 16.5\% & 29.1\% & 76.9\% & 4.2\% \\
0.8--0.9 keV & 82 & 6354 & 16.8\% & 28.7\% & 76.5\% & 3.3\% \\
0.9--1.0 keV & 82 & 5983 & 16.1\% & 27.4\% & 71.7\% & 3.3\% \\
1.0--2.0 keV & 82 & 8072 & 17.7\% & 32.8\% & 97.8\% & 2.4\% \\
\hline
\end{tabular}
\end{table*}

\subsection{Validation by reconstruction method}
\label{sect:validation_method}

We next separate the validation sample according to how each segmented region is reconstructed. Empirically constrained regions are measured directly from fully covered observations, whereas profile-assisted regions require radial profile compensation because they are not fully covered in the adopted CMOS~33 sample. The same residual metric, defined in Equation~\ref{eq:fractional_residual}, and 20-count threshold are applied to both classes.

Table~\ref{tab:validation_by_method} shows that the empirically constrained regions contribute 94.5\% of the compared region--observation--energy samples, while the profile-assisted regions contribute 5.5\%. The profile-assisted class has larger typical residuals: the median $|\delta|$ increases from 16.6\% to 24.5\%, and the 68th-percentile value increases from 29.3\% to 42.5\%. The 90th-percentile value changes more moderately, from 80.1\% to 88.0\%.

The larger typical residuals of the profile-assisted class are expected because these regions are preferentially located in faint or geometrically truncated parts of the PSF. Their residuals therefore reflect both lower photon statistics and the uncertainty introduced by radial profile compensation. Because this compensation uses the smoothed upper-envelope profile, it can also introduce a high-side tendency in the profile-assisted reconstruction. This comparison identifies profile-assisted regions as an important but limited contributor to the remaining model discrepancies.

\begin{table*}[!htbp]
\centering
\caption{
Validation statistics grouped by reconstruction method. The model contains
202 empirically constrained regions and 62 profile-assisted regions in each
energy band. The residual statistics are calculated from
$|\delta_{i,j,k}|$ defined in Equation~\ref{eq:fractional_residual}, using
all seven energy bands and only segmented regions with
$C^{\rm obs}_{i,j,k}\geq20$. The ``Compared samples'' column gives the
number of region--observation--energy comparisons satisfying this threshold,
and the sample fraction is computed relative to the total of 41,476 compared
samples.
}
\label{tab:validation_by_method}
\footnotesize
\setlength{\tabcolsep}{3pt}
\renewcommand{\arraystretch}{1.15}
\begin{tabular}{lrrrrrr}
\hline
Reconstruction class &
Model regions &
Compared samples &
Sample fraction &
Median $|\delta|$ &
$P_{68}(|\delta|)$ &
$P_{90}(|\delta|)$ \\
\hline
Empirically constrained & 202 & 39,178 & 94.5\% & 16.6\% & 29.3\% & 80.1\% \\
Profile-assisted        &  62 &  2,298 &  5.5\% & 24.5\% & 42.5\% & 88.0\% \\
\hline
\end{tabular}
\end{table*}

\subsection{Residuals by region type}
\label{sect:validation_regions}

\begin{figure*}[!htbp]
    \centering
    \includegraphics[width=0.85\textwidth]
    {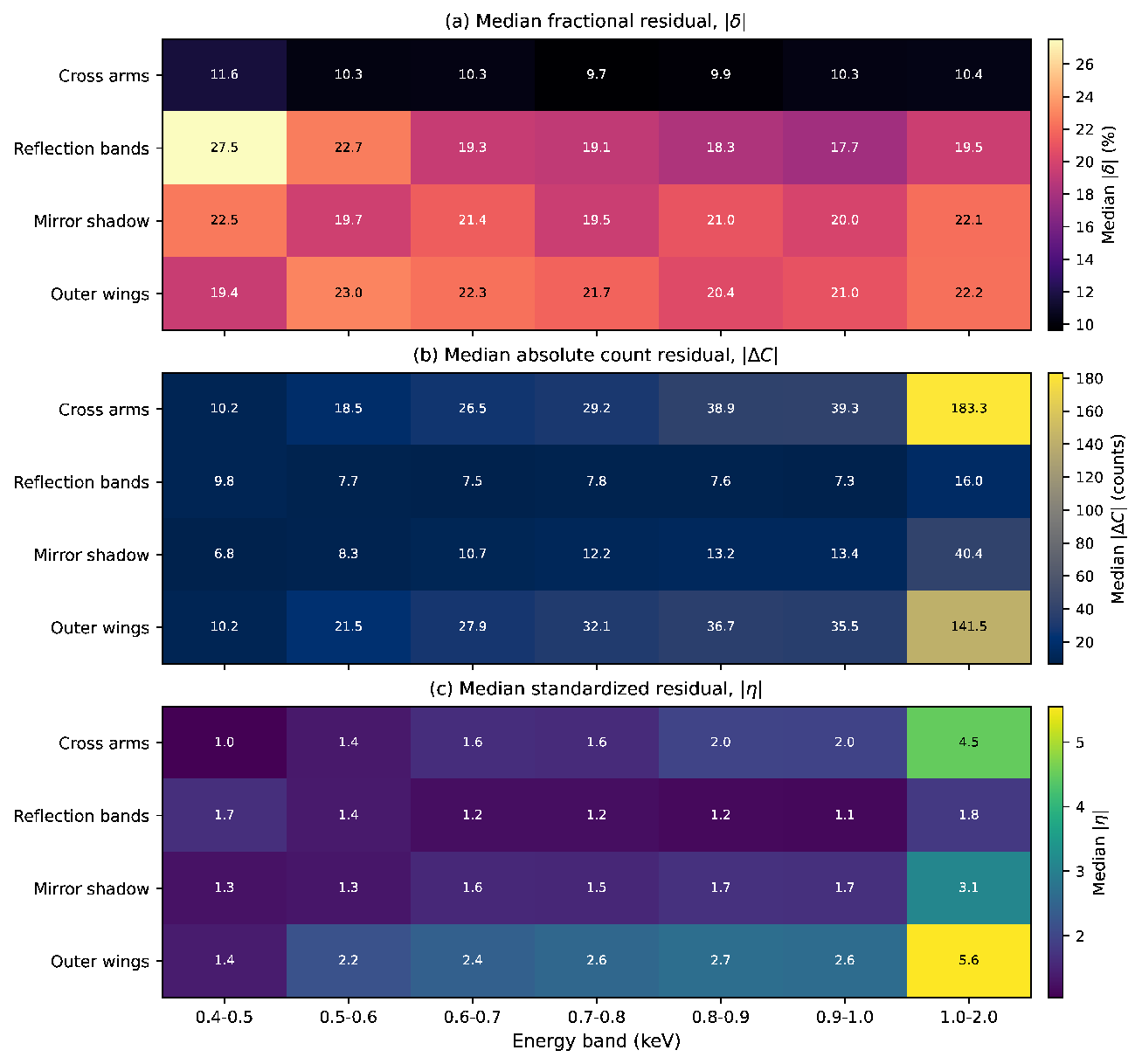}
    \caption{
    Full-sample residual diagnostics grouped by energy band and PSF region type. Panel~(a) shows the median fractional residual $|\delta|$, panel~(b) the median absolute count residual $|\Delta C|$, and panel~(c) the median standardized residual $|\eta|$. Each value combines all retained CMOS~33 pointings and includes only regions with at least 20 observed counts.
    }
    \label{fig:validation_heatmap}
\end{figure*}

Finally, we group the residuals by functional region type and energy band. 
Figure~\ref{fig:validation_heatmap} compares the median fractional residual $|\delta|$, absolute count residual $|\Delta C|$, and standardized residual $|\eta|$ for each PSF component. 

The three measures do not necessarily rank the PSF components in the same way. The cross arms have the smallest median fractional residuals, 9.7\%--11.6\%, but their median $|\Delta C|$ reaches 183.3 counts in the 1.0--2.0~keV band. The reflection bands show larger fractional residuals, 17.7\%--27.5\%, but smaller median $|\Delta C|$ values of 7.3--16.0 counts. The standardized residuals are generally modest below 1~keV but increase at 1.0--2.0~keV, reaching median $|\eta|=4.5$, 3.1, and 5.6 for the cross arms, mirror shadow, and outer wings, respectively.

Source-position effects also contribute through detector-edge truncation, but this dependence cannot be represented by the distance to the nearest CMOS boundary alone; it also depends on the truncation direction and on which cross arm, reflection band, mirror shadow, or outer wing structures are clipped.

For the empirically constrained regions, the full-containment criterion causes different regions to sample different subsets of source positions. A diagnostic based on the distance to the nearest CMOS boundary, $d_{\rm edge}$, gives median signed residuals of $-9.9\%$, $+6.4\%$, and $+6.7\%$ for $d_{\rm edge}<500$,
$500\leq d_{\rm edge}<1000$, and $d_{\rm edge}\geq1000$ pixels, respectively, indicating a source-position-dependent residual pattern rather than a uniform bias.

\subsection{Applicability in threshold-based masking}
\label{sect:validation_application}

For a detector region or pixel $p$ in energy band $k$, the predicted contamination surface brightness is
\begin{equation}
S_{p,k}
=
\frac{CR_{{\rm cfs},k}\mathcal{R}_{p,k}}{A_p},
\label{eq:contamination_surface_brightness}
\end{equation}
where $CR_{{\rm cfs},k}$ is the source count rate within the central aperture, $\mathcal{R}_{p,k}$ is the modeled photon-count ratio, and $A_p$ is the region area in detector pixels. A region is masked when $S_{p,k}>T_k$ in at least one energy band, where $T_k$ is the adopted contamination threshold.

The thresholds were derived from a representative WXT observation (observation ID 11904195569; CMOS~1) toward $(l,b)=(128.01^\circ,6.80^\circ)$, with an effective exposure of about 5.4~ks and no detected point sources. The measured count rates in the seven energy bands were adopted as the corresponding threshold levels:

{\small
\[
\begin{aligned}
T_k = {}&(1.56,\ 3.16,\ 2.48,\ 2.02,\ 2.12,\ 1.76,\ 15.2)\\
&\times 10^{-8}\ {\rm counts\ s^{-1}\ pixel^{-1}} .
\end{aligned}
\]}

\begin{figure*}[htbp]
    \centering
    \includegraphics[width=0.85\textwidth]
    {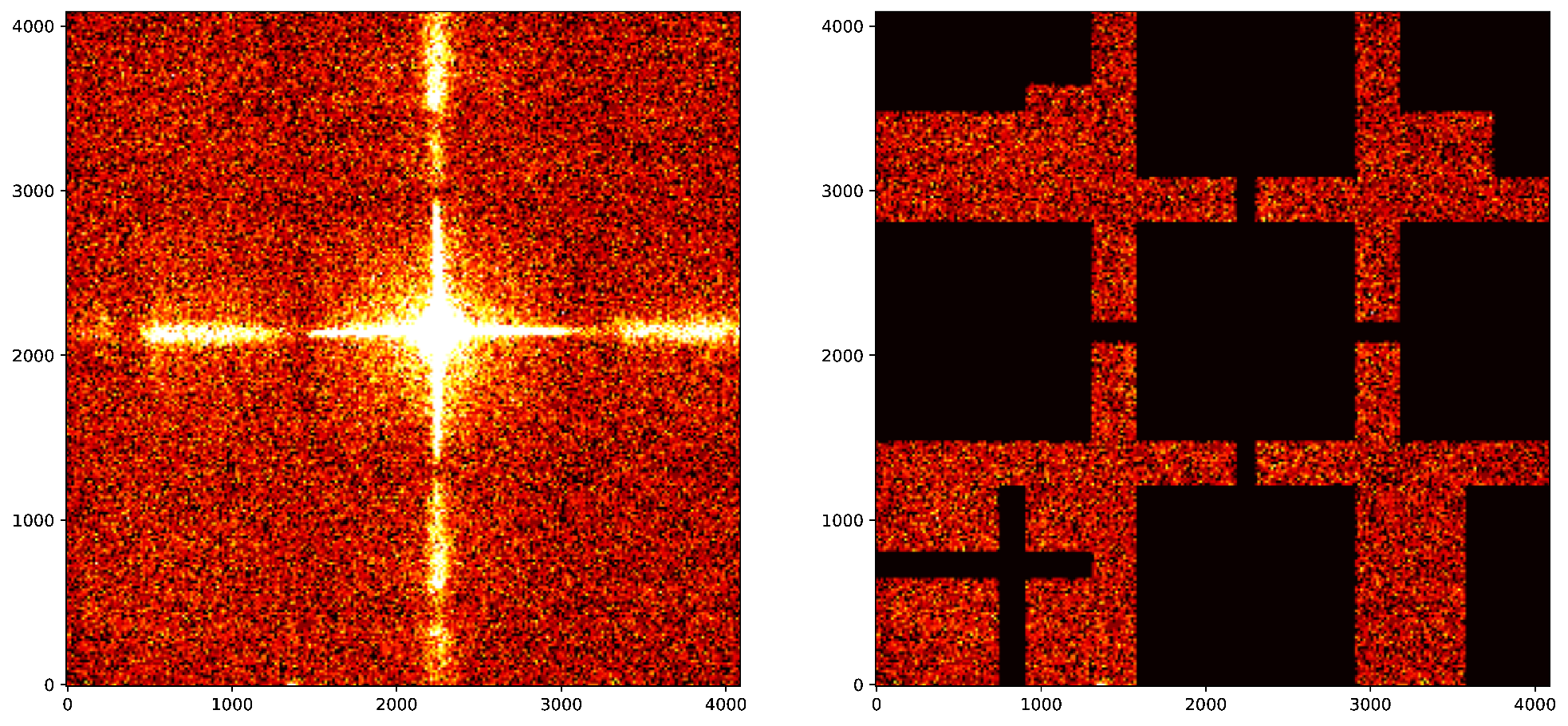}
    \caption{
    WXT image of Cyg~X-2. Left: original observation. Right: the same image after masking regions in which the predicted point-source contamination exceeds the adopted threshold.
    }
    \label{fig:cygx2}
\end{figure*}

Figure~\ref{fig:cygx2} shows an example of this masking procedure for Cyg~X-2. The reconstructed PSF is used to predict the surrounding contamination, and regions for which the predicted contamination exceeds the adopted threshold are masked.

The band-wise median visible-flux bias, $\widetilde{B}_k={\rm median}_j(B_{j,k})$, is calculated from the $B_{j,k}$ values defined in Equation~\ref{eq:total_flux_bias}. The corresponding bias in predicted contamination is approximately $\Delta S_{p,k}\simeq \widetilde{B}_k S_{p,k}$. At the masking boundary, $S_{p,k}=T_k$, this gives

{\small
\[
\begin{aligned}
\Delta S_{k,{\rm thr}}
&\simeq \widetilde{B}_kT_k
= (0.92,\ 2.34,\ 1.56,\\
&\quad 0.85,\ 0.70,\ 0.58,\ 3.65)\\
&\times10^{-9}\ {\rm counts\ s^{-1}\ pixel^{-1}}.
\end{aligned}
\]}

Thus, the bias is most relevant for regions close to the masking threshold; regions well above or below the threshold retain the same masking classification. The applicable criterion is the predicted contamination relative to $T_k$, rather than a universal point-source-to-diffuse-emission flux ratio.

The same masking criterion can be applied to adjacent CMOS detectors after projecting the source-centered PSF onto the neighboring detector, with the contamination on each CMOS evaluated using the corresponding detector-specific calibration when available. As a reference for the distant wings, the mean smoothed-maximum radial-profile amplitude at $|r|\geq1500$ pixels is 0.17\%--0.42\% of $C_{\rm cfs}$ across the seven energy bands. This is a local wing amplitude rather than an integrated adjacent-CMOS flux fraction, which depends on source position, spectrum, and detector geometry.

The geometric framework can in principle be extended to multiple CMOS detectors using the same source-centered PSF representation and detector-coordinate projection. A full multi-CMOS implementation, including detector-specific calibration, remains future work.

\section{Summary}
\label{sect:summary}

The empirical PSF model developed in this work provides a practical detector-coordinate description of the extended lobster-eye response of EP/WXT. It is intended for predicting bright-source contamination in analyses of diffuse or extended X-ray emission, where photons from a bright point source can be redistributed over a large fraction of a CMOS detector. Regions exceeding the adopted contamination threshold can then be identified for masking.

The use of smoothed maximum profiles is a methodological choice aimed at preserving the extended envelope of the cruciform structure. A mean profile can be suppressed when part of the extended PSF is truncated by the detector boundary, whereas the smoothed maximum profile provides a high-side, upper-envelope representation of the visible wings. The internal validation shows median absolute regional residuals of 16.1--17.7\% across the seven energy bands and median visible-flux biases below 7.4\%. The cross arms are reconstructed most reliably, while the largest discrepancies occur in the reflection bands, mirror shadow structures, outer wings, and profile-assisted regions.

The current model still has several limitations. The present validation is an internal consistency check based on the retained Sco~X-1 sample, and independent validation with additional bright sources remains future work. The treatment of off-axis regions through horizontal and vertical radial profiles is approximate, and the source-position dependence of mirror shadow and reflection band structures is not yet fully parameterized. These limitations mainly affect faint peripheral structures and geometrically truncated regions.

In summary, this work constructs an empirical, energy-dependent CMOS~33 reference PSF model for EP/WXT using laboratory comparisons and in-flight Sco~X-1 observations. The model provides a practical basis for bright-source contamination prediction. Although it is constructed from CMOS~33 data, it provides a useful first-order reference for the WXT extended PSF; more accurate detector-specific PSF modeling will require further characterization of detector-to-detector differences and source-position dependence.

\begin{acknowledgements}
We thank the referee for their detailed and constructive feedback.
This work is based on the data obtained with the Einstein Probe (EP), also known as `Tianguan'. EP is led by the Chinese Academy of Sciences, in collaboration with the European Space Agency, the Max Planck Institute for Extraterrestrial Physics (Germany), and the Centre National d'Études Spatiales (France).
This work is supported by the National Key R\&D Program of China (No.~2025YFF0511100) and the National Natural Science Foundation of China (grant No.~12473100).
The research is partly supported by the Operation, Maintenance and Upgrading Fund for Astronomical Telescopes and Facility Instruments, budgeted from the Ministry of Finance of China (MOF) and administrated by the Chinese Academy of Sciences (CAS).
J. M. acknowledges support from the Tsinghua Dushi Program 53121200125. A reproduction package is available in \href{https://zenodo.org/records/23852542}{10.5281/zenodo.23852542}.
\end{acknowledgements}

\bibliography{bibtex}

@article{Yuan2025,
   title={Science objectives of the Einstein Probe mission},
   volume={68},
   ISSN={1869-1927},
   url={http://dx.doi.org/10.1007/s11433-024-2600-3},
   DOI={10.1007/s11433-024-2600-3},
   number={3},
   journal={Science China Physics, Mechanics \&amp; Astronomy},
   publisher={Springer Science and Business Media LLC},
   author={Yuan, Weimin and Dai, Lixin and Feng, Hua and Jin, Chichuan and Jonker, Peter and Kuulkers, Erik and Liu, Yuan and Nandra, Kirpal and O’Brien, Paul and Piro, Luigi and Rau, Arne and Rea, Nanda and Sanders, Jeremy and Tao, Lian and Wang, Junfeng and Wu, Xuefeng and Zhang, Bing and Zhang, Shuangnan and Ai, Shunke and Buchner, Johannes and Bulbul, Esra and Chen, Hechao and Chen, Minghua and Chen, Yong and Chen, Yu-Peng and Coleiro, Alexis and Zelati, Francesco Coti and Dai, Zigao and Fan, Xilong and Fan, Zhou and Friedrich, Susanne and Gao, He and Ge, Chong and Ge, Mingyu and Geng, Jinjun and Ghirlanda, Giancarlo and Gianfagna, Giulia and Gou, Lijun and Guillot, Sébastien and Hou, Xian and Hu, Jingwei and Huang, Yongfeng and Ji, Long and Jia, Shumei and Komossa, S. and Kong, Albert K. H. and Lan, Lin and Li, An and Li, Ang and Li, Chengkui and Li, Dongyue and Li, Jian and Li, Zhaosheng and Ling, Zhixing and Liu, Ang and Liu, Jinzhong and Liu, Liangduan and Liu, Zhu and Luo, Jiawei and Ma, Ruican and Maggi, Pierre and Maitra, Chandreyee and Marino, Alessio and Ng, Stephen Chi-Yung and Pan, Haiwu and Rukdee, Surangkhana and Soria, Roberto and Sun, Hui and Tam, Pak-Hin Thomas and Thakur, Aishwarya Linesh and Tian, Hui and Troja, Eleonora and Wang, Wei and Wang, Xiangyu and Wang, Yanan and Wei, Junjie and Wen, Sixiang and Wu, Jianfeng and Wu, Ting and Xiao, Di and Xu, Dong and Xu, Renxin and Xu, Yanjun and Xu, Yu and Yang, Haonan and You, Bei and Yu, Heng and Yu, Yunwei and Zhang, Binbin and Zhang, Chen and Zhang, Guobao and Zhang, Liang and Zhang, Wenda and Zhang, Yu and Zhou, Ping and Zou, Zecheng},
   year={2025},
   month=Jan }

@ARTICLE{Angel1979,
       author = {{Angel}, J.~R.~P.},
        title = "{Lobster eyes as X-ray telescopes.}",
      journal = {\apj},
         year = 1979,
        month = oct,
       volume = {233},
        pages = {364-373},
          doi = {10.1086/157397},
       adsurl = {https://ui.adsabs.harvard.edu/abs/1979ApJ...233..364A}
}

@ARTICLE{Cheng2024,
       author = {{Cheng}, Huaqing and {Ling}, Zhixing and {Zhang}, Chen and {Sun}, Xiaojin and {Sun}, Shengli and {Liu}, Yuan and {Dai}, Yanfeng and {Jia}, Zhenqing and {Pan}, Haiwu and {Wang}, Wenxin and {Zhao}, Donghua and {Chen}, Yifan and {Cheng}, Zhiwei and {Fu}, Wei and {Han}, Yixiao and {Li}, Junfei and {Li}, Zhengda and {Ma}, Xiaohao and {Xue}, Yulong and {Yan}, Ailiang and {Zhang}, Qiang and {Wang}, Yusa and {Yang}, Xiongtao and {Zhao}, Zijian and {Yuan}, Weimin},
        title = "{Ground calibration result of the Lobster Eye Imager for Astronomy}",
      journal = {Experimental Astronomy},
         year = 2024,
        month = mar,
       volume = {57},
       number = {2},
          eid = {10},
        pages = {10},
          doi = {10.1007/s10686-024-09932-0},
archivePrefix = {arXiv},
       eprint = {2312.06964},
 primaryClass = {astro-ph.IM},
       adsurl = {https://ui.adsabs.harvard.edu/abs/2024ExA....57...10C}
}

@ARTICLE{Cheng2025,
       author = {{Cheng}, Huaqing and {Zhang}, Chen and {Ling}, Zhixing and {Sun}, Xiaojin and {Sun}, Shengli and {Liu}, Yuan and {Dai}, Yanfeng and {Jia}, Zhenqing and {Pan}, Haiwu and {Wang}, Wenxin and {Zhao}, Donghua and {Chen}, Yifan and {Cheng}, Zhiwei and {Fu}, Wei and {Han}, Yixiao and {Li}, Junfei and {Li}, Zhengda and {Ma}, Xiaohao and {Xue}, Yulong and {Yan}, Ailiang and {Zhang}, Qiang and {Wang}, Yusa and {Yang}, Xiongtao and {Zhao}, Zijian and {Li}, Longhui and {Jin}, Ge and {Yuan}, Weimin},
        title = "{Ground calibration result of the wide-field X-ray telescope (WXT) onboard the Einstein probe}",
      journal = {Experimental Astronomy},
         year = 2025,
        month = oct,
       volume = {60},
       number = {2},
          eid = {15},
        pages = {15},
          doi = {10.1007/s10686-025-10025-9},
archivePrefix = {arXiv},
       eprint = {2505.18939},
 primaryClass = {astro-ph.IM},
       adsurl = {https://ui.adsabs.harvard.edu/abs/2025ExA....60...15C}
}

@INPROCEEDINGS{Willingale2016,
       author = {{Willingale}, R. and {Pearson}, J.~F. and {Martindale}, A. and {Feldman}, C.~H. and {Fairbend}, R. and {Schyns}, E. and {Petit}, S. and {Osborne}, J.~P. and {O'Brien}, P.~T.},
        title = "{Aberrations in square pore micro-channel optics used for x-ray lobster eye telescopes}",
    booktitle = {Space Telescopes and Instrumentation 2016: Ultraviolet to Gamma Ray},
         year = 2016,
       editor = {{den Herder}, Jan-Willem A. and {Takahashi}, Tadayuki and {Bautz}, Marshall},
       series = {Society of Photo-Optical Instrumentation Engineers (SPIE) Conference Series},
       volume = {9905},
        month = jul,
          eid = {99051Y},
        pages = {99051Y},
          doi = {10.1117/12.2232946},
       adsurl = {https://ui.adsabs.harvard.edu/abs/2016SPIE.9905E..1YW}
}

@INPROCEEDINGS{Zhao2014,
       author = {{Zhao}, Donghua and {Zhang}, Chen and {Yuan}, Weimin and {Willingale}, Richard and {Ling}, Zhixing and {Feng}, Hua and {Li}, Hong and {Ji}, Jianfeng and {Wang}, Wenxin and {Zhang}, Shuangnan},
        title = "{Ray tracing simulations for the wide-field x-ray telescope of the Einstein Probe mission based on Geant4 and XRTG4}",
    booktitle = {Space Telescopes and Instrumentation 2014: Ultraviolet to Gamma Ray},
         year = 2014,
       editor = {{Takahashi}, Tadayuki and {den Herder}, Jan-Willem A. and {Bautz}, Mark},
       series = {Society of Photo-Optical Instrumentation Engineers (SPIE) Conference Series},
       volume = {9144},
        month = jul,
          eid = {91444E},
        pages = {91444E},
          doi = {10.1117/12.2055434},
       adsurl = {https://ui.adsabs.harvard.edu/abs/2014SPIE.9144E..4EZ}
}

@ARTICLE{zhao2017,
       author = {{Zhao}, Donghua and {Zhang}, Chen and {Yuan}, Weimin and {Zhang}, Shuangnan and {Willingale}, Richard and {Ling}, Zhixing},
        title = "{Geant4 simulations of a wide-angle x-ray focusing telescope}",
      journal = {Experimental Astronomy},
         year = 2017,
        month = jun,
       volume = {43},
       number = {3},
        pages = {267-283},
          doi = {10.1007/s10686-017-9534-5},
archivePrefix = {arXiv},
       eprint = {1703.09380},
 primaryClass = {astro-ph.IM},
       adsurl = {https://ui.adsabs.harvard.edu/abs/2017ExA....43..267Z}
}

@ARTICLE{Schmidt1975,
title = {A proposed X-ray focusing device with wide field of view for use in X-ray astronomy},
journal = {Nuclear Instruments and Methods},
volume = {127},
number = {2},
pages = {285-292},
year = {1975},
issn = {0029-554X},
doi = {https://doi.org/10.1016/0029-554X(75)90501-7},
url = {https://www.sciencedirect.com/science/article/pii/0029554X75905017},
author = {W.K.H. Schmidt}
}

@ARTICLE{Kaaret1992,
       author = {{Kaaret}, P. and {Geissbuehler}, P. and {Chen}, A. and {Glavinas}, E.},
        title = "{X-ray focusing using microchannel plates}",
      journal = {\ao},
         year = 1992,
        month = dec,
       volume = {31},
       number = {34},
        pages = {7339-7343},
          doi = {10.1364/AO.31.007339},
       adsurl = {https://ui.adsabs.harvard.edu/abs/1992ApOpt..31.7339K}
}

@ARTICLE{Fraser1993,
title = {X-ray focusing using square-pore microchannel plates First observation of cruxiform image structure},
journal = {Nuclear Instruments and Methods in Physics Research Section A: Accelerators, Spectrometers, Detectors and Associated Equipment},
volume = {324},
number = {1},
pages = {404-407},
year = {1993},
issn = {0168-9002},
doi = {https://doi.org/10.1016/0168-9002(93)91003-6},
url = {https://www.sciencedirect.com/science/article/pii/0168900293910036},
author = {G.W. Fraser and A.N. Brunton and J.E. Lees and J.F. Pearson and W.B. Feller}
}

@ARTICLE{Willingale1998,
       author = {{Willingale}, R. and {Fraser}, G.~W. and {Brunton}, A.~N. and {Martin}, A.~P.},
        title = "{Hard X-ray imaging with microchannel plate optics}",
      journal = {Experimental Astronomy},
         year = 1998,
        month = jan,
       volume = {8},
       number = {4},
        pages = {281-296},
          doi = {10.1023/A:1008099315152},
       adsurl = {https://ui.adsabs.harvard.edu/abs/1998ExA.....8..281W}
}

@Inbook{Hudec2024,
author="Hudec, Rene
and Feldman, Charly",
editor="Bambi, Cosimo
and Santangelo, Andrea",
title="Lobster Eye X-ray Optics",
bookTitle="Handbook of X-ray and Gamma-ray Astrophysics",
year="2024",
publisher="Springer Nature Singapore",
address="Singapore",
pages="137--175",
isbn="978-981-19-6960-7",
doi="10.1007/978-981-19-6960-7_3",
url="https://doi.org/10.1007/978-981-19-6960-7_3"
}

@ARTICLE{Zhang2022,
       author = {{Zhang}, C. and {Ling}, Z.~X. and {Sun}, X.~J. and {Sun}, S.~L. and {Liu}, Y. and {Li}, Z.~D. and {Xue}, Y.~L. and {Chen}, Y.~F. and {Dai}, Y.~F. and {Jia}, Z.~Q. and {Liu}, H.~Y. and {Zhang}, X.~F. and {Zhang}, Y.~H. and {Zhang}, S.~N. and {Chen}, F.~S. and {Cheng}, Z.~W. and {Fu}, W. and {Han}, Y.~X. and {Li}, H. and {Li}, J.~F. and {Li}, Y. and {Liu}, P.~R. and {Ma}, X.~H. and {Tang}, Y.~J. and {Wang}, C.~B. and {Xie}, R.~J. and {Yan}, A.~L. and {Zhang}, Q. and {Jiang}, B.~W. and {Jin}, G. and {Li}, L.~H. and {Qiu}, X.~B. and {Su}, D.~T. and {Sun}, J.~N. and {Xu}, Z. and {Zhang}, S.~K. and {Zhang}, Z. and {Zhang}, N. and {Bi}, X.~Z. and {Cai}, Z.~M. and {He}, J.~W. and {Liu}, H.~Q. and {Zhu}, X.~C. and {Cheng}, H.~Q. and {Cui}, C.~Z. and {Fan}, D.~W. and {Hu}, H.~B. and {Huang}, M.~H. and {Jin}, C.~C. and {Li}, D.~Y. and {Pan}, H.~W. and {Wang}, W.~X. and {Xu}, Y.~F. and {Yang}, X. and {Zhang}, B. and {Zhang}, M. and {Zhang}, W.~D. and {Zhao}, D.~H. and {Bai}, M. and {Ji}, Z. and {Liu}, Y.~R. and {Ma}, F.~L. and {Su}, J. and {Tong}, J.~Z. and {Wang}, Y.~S. and {Zhao}, Z.~J. and {Feldman}, C. and {O'Brien}, P. and {Osborne}, J.~P. and {Willingale}, R. and {Burwitz}, V. and {Hartner}, G. and {Langmeier}, A. and {M{\"u}ller}, T. and {Rukdee}, S. and {Schmidt}, T. and {Kuulkers}, E. and {Yuan}, W.},
        title = "{First Wide Field-of-view X-Ray Observations by a Lobster-eye Focusing Telescope in Orbit}",
      journal = {\apjl},
         year = 2022,
        month = dec,
       volume = {941},
       number = {1},
          eid = {L2},
        pages = {L2},
          doi = {10.3847/2041-8213/aca32f},
archivePrefix = {arXiv},
       eprint = {2211.10007},
 primaryClass = {astro-ph.HE},
       adsurl = {https://ui.adsabs.harvard.edu/abs/2022ApJ...941L...2Z}
}

@ARTICLE{Ling2023,
       author = {{Ling}, Z.~X. and {Sun}, X.~J. and {Zhang}, C. and {Sun}, S.~L. and {Jin}, G. and {Zhang}, S.~N. and {Zhang}, X.~F. and {Chang}, J.~B. and {Chen}, F.~S. and {Chen}, Y.~F. and {Cheng}, Z.~W. and {Fu}, W. and {Han}, Y.~X. and {Li}, H. and {Li}, J.~F. and {Li}, Y. and {Li}, Z.~D. and {Liu}, P.~R. and {Lv}, Y.~H. and {Ma}, X.~H. and {Tang}, Y.~J. and {Wang}, C.~B. and {Xie}, R.~J. and {Xue}, Y.~L. and {Yan}, A.~L. and {Zhang}, Q. and {Bao}, C.~Y. and {Cai}, H.~B. and {Cheng}, H.~Q. and {Cui}, C.~Z. and {Dai}, Y.~F. and {Fan}, D.~W. and {Hu}, H.~B. and {Hu}, J.~W. and {Huang}, M.~H. and {Jia}, Z.~Q. and {Jin}, C.~C. and {Li}, D.~Y. and {Li}, J.~Q. and {Liu}, H.~Y. and {Liu}, M.~J. and {Liu}, Y. and {Pan}, H.~W. and {Qiu}, Y.~L. and {Sugizaki}, M. and {Sun}, H. and {Wang}, W.~X. and {Wang}, Y.~L. and {Wu}, Q.~Y. and {Xu}, X.~P. and {Xu}, Y.~F. and {Yang}, H.~N. and {Yang}, X. and {Zhang}, B. and {Zhang}, M. and {Zhang}, W.~D. and {Zhang}, Z. and {Zhao}, D.~H. and {Cong}, X.~Q. and {Jiang}, B.~W. and {Li}, L.~H. and {Qiu}, X.~B. and {Sun}, J.~N. and {Su}, D.~T. and {Wang}, J. and {Wu}, C. and {Xu}, Z. and {Yang}, X.~M. and {Zhang}, S.~K. and {Zhang}, Z. and {Zhang}, N. and {Zhu}, Y.~F. and {Ban}, H.~Y. and {Bi}, X.~Z. and {Cai}, Z.~M. and {Chen}, W. and {Chen}, X. and {Chen}, Y.~H. and {Cui}, Y. and {Duan}, X.~L. and {Feng}, Z.~G. and {Gao}, Y. and {He}, J.~W. and {He}, T. and {Huang}, J.~J. and {Li}, F. and {Li}, J.~S. and {Li}, T.~J. and {Li}, T.~T. and {Liu}, H.~Q. and {Liu}, L. and {Liu}, R. and {Liu}, S. and {Meng}, N. and {Shi}, Q. and {Sun}, A.~T. and {Wang}, Y.~M. and {Wang}, Y.~B. and {Wu}, H.~C. and {Xu}, D.~X. and {Yang}, Y.~Q. and {Yang}, Y. and {Yu}, X.~S. and {Zhang}, K.~X. and {Zhang}, Y.~L. and {Zhang}, Y.~H. and {Zhang}, Y.~T. and {Zhou}, H. and {Zhu}, X.~C. and {Cheng}, J.~S. and {Qin}, L. and {Wang}, L. and {Wang}, Q.~L. and {Bai}, M. and {Gao}, R.~L. and {Ji}, Z. and {Liu}, Y.~R. and {Ma}, F.~L. and {Shi}, Y.~J. and {Su}, J. and {Tan}, Y.~Y. and {Tong}, J.~Z. and {Xu}, H.~T. and {Xue}, C.~B. and {Xue}, G.~F. and {Yuan}, W.},
        title = "{The Lobster Eye Imager for Astronomy Onboard the SATech-01 Satellite}",
      journal = {Research in Astronomy and Astrophysics},
         year = 2023,
        month = sep,
       volume = {23},
       number = {9},
          eid = {095007},
        pages = {095007},
          doi = {10.1088/1674-4527/acd593},
archivePrefix = {arXiv},
       eprint = {2305.14895},
 primaryClass = {astro-ph.IM},
       adsurl = {https://ui.adsabs.harvard.edu/abs/2023RAA....23i5007L}
}

@ARTICLE{Cheng2026LEIA,
       author = {{Cheng}, Huaqing and {Pan}, Hai-Wu and {Liu}, Yuan and {Hu}, Jingwei and {Yang}, Haonan and {Zhao}, Donghua and {Ling}, Zhixing and {Liu}, He-Yang and {Chen}, Yifan and {Sun}, Xiaojin and {Li}, Longhui and {Jin}, Ge and {Zhang}, Chen and {Zhang}, Shuang-Nan and {Yuan}, Weimin},
        title = "{In-flight calibration of the Lobster Eye Imager for Astronomy}",
      journal = {\aap},
         year = 2026,
        month = jun,
       volume = {710},
          eid = {A208},
        pages = {A208},
          doi = {10.1051/0004-6361/202556050},
archivePrefix = {arXiv},
       eprint = {2506.20369},
 primaryClass = {astro-ph.IM},
       adsurl = {https://ui.adsabs.harvard.edu/abs/2026A&A...710A.208C}
}

@ARTICLE{Read2011,
       author = {{Read}, A.~M. and {Rosen}, S.~R. and {Saxton}, R.~D. and {Ramirez}, J.},
        title = "{A new comprehensive 2D model of the point spread functions of the XMM-Newton EPIC telescopes: spurious source suppression and improved positional accuracy}",
      journal = {\aap},
         year = 2011,
        month = oct,
       volume = {534},
          eid = {A34},
        pages = {A34},
          doi = {10.1051/0004-6361/201117525},
archivePrefix = {arXiv},
       eprint = {1108.4835},
 primaryClass = {astro-ph.IM},
       adsurl = {https://ui.adsabs.harvard.edu/abs/2011A&A...534A..34R}
}

@ARTICLE{Clerc2018,
       author = {{Clerc}, N. and {Ramos-Ceja}, M.~E. and {Ridl}, J. and {Lamer}, G. and {Brunner}, H. and {Hofmann}, F. and {Comparat}, J. and {Pacaud}, F. and {K{\"a}fer}, F. and {Reiprich}, T.~H. and {Merloni}, A. and {Schmid}, C. and {Brand}, T. and {Wilms}, J. and {Friedrich}, P. and {Finoguenov}, A. and {Dauser}, T. and {Kreykenbohm}, I.},
        title = "{Synthetic simulations of the extragalactic sky seen by eROSITA. I. Pre-launch selection functions from Monte-Carlo simulations}",
      journal = {\aap},
         year = 2018,
        month = sep,
       volume = {617},
          eid = {A92},
        pages = {A92},
          doi = {10.1051/0004-6361/201732119},
archivePrefix = {arXiv},
       eprint = {1806.08652},
 primaryClass = {astro-ph.CO},
       adsurl = {https://ui.adsabs.harvard.edu/abs/2018A&A...617A..92C}
}

@ARTICLE{Liu2022Clusters,
       author = {{Liu}, A. and {Bulbul}, E. and {Ghirardini}, V. and {Liu}, T. and {Klein}, M. and {Clerc}, N. and {{\"O}zsoy}, Y. and {Ramos-Ceja}, M.~E. and {Pacaud}, F. and {Comparat}, J. and {Okabe}, N. and {Bahar}, Y.~E. and {Biffi}, V. and {Brunner}, H. and {Br{\"u}ggen}, M. and {Buchner}, J. and {Ider Chitham}, J. and {Chiu}, I. and {Dolag}, K. and {Gatuzz}, E. and {Gonzalez}, J. and {Hoang}, D.~N. and {Lamer}, G. and {Merloni}, A. and {Nandra}, K. and {Oguri}, M. and {Ota}, N. and {Predehl}, P. and {Reiprich}, T.~H. and {Salvato}, M. and {Schrabback}, T. and {Sanders}, J.~S. and {Seppi}, R. and {Thibaud}, Q.},
        title = "{The eROSITA Final Equatorial-Depth Survey (eFEDS). Catalog of galaxy clusters and groups}",
      journal = {\aap},
         year = 2022,
        month = may,
       volume = {661},
          eid = {A2},
        pages = {A2},
          doi = {10.1051/0004-6361/202141120},
archivePrefix = {arXiv},
       eprint = {2106.14518},
 primaryClass = {astro-ph.CO},
       adsurl = {https://ui.adsabs.harvard.edu/abs/2022A&A...661A...2L}
}

@ARTICLE{Snowden2008,
	author = {{Snowden, S. L.} and {Mushotzky, R. F.} and {Kuntz, K. D.} and {Davis, D. S.}},
	title = {A catalog of galaxy clusters observed by XMM-Newton*},
	DOI= "10.1051/0004-6361:20077930",
	url= "https://doi.org/10.1051/0004-6361:20077930",
	journal = {A\&A},
	year = 2008,
	volume = 478,
	number = 2,
	pages = "615-658",
}

@ARTICLE{Gu2020FeL,
       author = {{Gu}, Liyi and {Shah}, Chintan and {Mao}, Junjie and {Raassen}, Ton and {de Plaa}, Jelle and {Pinto}, Ciro and {Akamatsu}, Hiroki and {Werner}, Norbert and {Simionescu}, Aurora and {Mernier}, Fran{\c{c}}ois and {Sawada}, Makoto and {Mohanty}, Pranav and {Amaro}, Pedro and {Gu}, Ming Feng and {Porter}, F. Scott and {Crespo L{\'o}pez-Urrutia}, Jos{\'e} R. and {Kaastra}, Jelle S.},
        title = "{X-ray spectra of the Fe-L complex. II. Atomic data constraints from the EBIT experiment and X-ray grating observations of Capella}",
      journal = {\aap},
         year = 2020,
        month = sep,
       volume = {641},
          eid = {A93},
        pages = {A93},
          doi = {10.1051/0004-6361/202037948},
archivePrefix = {arXiv},
       eprint = {2007.03843},
 primaryClass = {astro-ph.HE},
       adsurl = {https://ui.adsabs.harvard.edu/abs/2020A&A...641A..93G}
}

@ARTICLE{Mao2022RMatrix,
       author = {{Mao}, Junjie and {Del Zanna}, G. and {Gu}, Liyi and {Zhang}, C.~Y. and {Badnell}, N.~R.},
        title = "{R-matrix Electron-impact Excitation Data for the H- and He-like Ions with Z = 6-30}",
      journal = {\apjs},
         year = 2022,
        month = dec,
       volume = {263},
       number = {2},
          eid = {35},
        pages = {35},
          doi = {10.3847/1538-4365/ac9c57},
archivePrefix = {arXiv},
       eprint = {2210.13427},
 primaryClass = {physics.atom-ph},
       adsurl = {https://ui.adsabs.harvard.edu/abs/2022ApJS..263...35M}
}
\bibliographystyle{raa}

\label{lastpage}

\end{document}